\documentclass{JFM-FLM_Au}
\usepackage{amsmath,amssymb}
\usepackage{bm}
\usepackage{graphicx}
\usepackage{epstopdf}
\usepackage{booktabs}
\usepackage{siunitx}
\makeatletter
\providecommand{\headerps@out}{}
\makeatother
\providecommand{\texorpdfstring}[2]{#1}

\newcommand{\bC}{\boldsymbol{C}}
\newcommand{\bJ}{\boldsymbol{J}}
\newcommand{\bu}{\boldsymbol{u}}
\newcommand{\bQ}{\boldsymbol{Q}}
\newcommand{\bLambda}{\boldsymbol{\Lambda}}

\newcommand{\bG}{\boldsymbol{G}}
\newcommand{\bI}{\boldsymbol{I}}
\newcommand{\bR}{\boldsymbol{R}}
\newcommand{\btau}{\boldsymbol{\tau}}
\newcommand{\bL}{\boldsymbol{L}}
\newcommand{\bU}{\boldsymbol{U}}
\newcommand{\tr}{\mathrm{tr}}
\newcommand{\Wi}{\mathrm{Wi}}

\lefttitle{W. Zhang,F. Luo, H. Cheng, X. Xia, H. Zhang and B. Yu}
\righttitle{Local principal-frame conformation formulation}

\begin{document}

\title{A local principal-frame conformation formulation for preserving large-scale features in cellular-driven elastic turbulence}

\author{Wenhua Zhang\aff{1,2}, Feng Luo\aff{1,2}, Haotian Cheng\aff{3}, Xue Xia\aff{1,2}, Hongna Zhang\aff{1,2,3} \and Bo Yu\aff{1,2}}
\affiliation{\aff{1}School of Petroleum Engineering, Yangtze University, Wuhan 430100, PR China
\aff{2}Hubei Key Laboratory of Low-Carbon and Safe Storage \& Transportation of Oil, Gas and New Energy (Yangtze University), Wuhan 430100, PR China
\aff{3}State Key Laboratory of Engines, Tianjin University, Tianjin 300350, PR China}
\corresau{Hongna Zhang, \email{hongna@yangtzeu.edu.cn}}

\maketitle

\begin{abstract}
Reliable simulation of viscoelastic flows at high Weissenberg numbers ($\Wi$) remains a central challenge because discretisation errors in the polymer conformation tensor can feed back into the momentum balance and alter macroscopic flow dynamics, instability thresholds and large-scale spatial organisation. Although algebraic reformulations preserve symmetric positive definiteness (SPD) and prevent numerical blow-up, their discrete stress feedback is not always physically neutral. In two-dimensional periodically forced Stokes cellular flows of a FENE-P fluid, we show that the widely used Cholesky-log formulation breaks the $x$--$y$ exchange symmetry of the forcing already in the steady laminar regime ($\Wi=3$--$5$) and locks the flow onto a persistently $y$-biased, weakly fluctuating wavy lattice at $\Wi=10$, whereas its upper-triangular counterpart produces the exact mirrored $x$-biased state. To overcome the high-Weissenberg-number problem without coordinate-ordered nonlinear factorisations or artificial stress diffusion, we introduce a local principal-frame conformation formulation (PFCF) that evolves the physical conformation tensor directly while aligning bounded convective reconstruction with the local principal stretching directions in a conservative, frame-consistent manner. Freed from coordinate locking, PFCF preserves fourfold laminar symmetry for $\Wi\le 5$, captures an unbiased transition to chaos at $\Wi=6$ and sustains statistically symmetric, cell-deforming elastic turbulence at $\Wi=10$. Diffusion-free PFCF simulations remain robust up to $\Wi=100$ on an enlarged domain, uncovering an intermittent high-elasticity regime in which elevated elastic energy and a suppressed kinetic-energy baseline are punctuated by energetic bursts and symmetric, bidirectional shear-banding episodes superimposed on an unbiased cellular mean imprint. These results establish that geometric consistency with the tensor eigenstructure—beyond algebraic positivity—is essential for faithfully capturing polymer-stress feedback and large-scale flow organisation in elastic turbulence.
\end{abstract}

\section{Introduction}

Viscoelastic fluids exhibit flow instabilities, sustained temporal oscillations, large-scale structural reorganisation and enhanced mixing even at vanishing Reynolds numbers \citep{groisman2000,groisman2004}. This regime of elastic turbulence is governed by the stretching, orientation and relaxation of polymer molecules together with nonlinear feedback between polymer stress and the velocity field, and its development depends sensitively on flow geometry, polymer extensibility and external forcing \citep{steinberg2021,datta2022}. As the Weissenberg number $\Wi$ increases, strong advection and deformation of the conformation tensor $\bC=\langle\bR\bR\rangle$ generate steep spatial gradients, giving rise to the high-Weissenberg-number problem (HWNP). Although $\bC$ is physically constrained to remain symmetric positive definite (SPD), standard discretisations can lose positive definiteness, develop spurious oscillations and blow up. Overcoming the HWNP involves constitutive stiffness, spatial transport errors, time integration and preservation of tensor admissibility \citep{alves2021}; reliable high-$\Wi$ simulations therefore require not only numerical stability, but also confidence that the discretisation does not distort polymer-stress feedback onto the flow.

Several numerical strategies have been developed to address the HWNP. Artificial stress diffusion suppresses steep gradients and improves robustness, yet it can artificially smear elastic structures and modify flow morphology \citep{sureshkumar1995}; moreover, added polymer-stress diffusion can itself trigger polymer diffusive instability and alter transition and turbulent evolution \citep{beneitez2023,couchman2024,lewy2024,beneitez2025}. Bounded and high-resolution convection schemes—such as total-variation-diminishing (TVD), MINMOD and weighted essentially non-oscillatory (WENO) discretisations applied directly to Cartesian conformation components \citep{min2001,yu2004,zhang2021}—mitigate spurious oscillations across steep stress layers without explicit diffusion; however, enforcing component-wise boundedness in a fixed Cartesian basis does not guarantee boundedness of the tensor eigenvalues and can still permit loss of SPD, motivating tensor-based interpolation along invariant eigenstructures \citep{zhang2023}. Alternatively, algebraic reformulations enforce SPD by construction through evolving transformed variables, notably the log-conformation representation \citep[LCR;][]{fattal2004,fattal2005}, Cholesky factorisation \citep{vaithianathan2003} and the symmetric square-root (SSR) formulation \citep{balci2011}. Although algebraically equivalent at the continuous level, these representations still require grid-based spatial reconstruction and are not discretely equivalent: prior comparisons have reported notable differences in stress fields, numerical stability and velocity statistics \citep{kane2009,hulsen2021,zhang2021}, whereas isolated local violations of SPD do not necessarily corrupt global physical statistics \citep{capocci2026}. Thus, preserving algebraic positivity alone does not guarantee that discrete stress feedback faithfully captures the underlying flow dynamics and macroscopic organisation.

Two-dimensional periodically forced cellular flows provide a canonical setting for isolating bulk elastic instabilities and testing numerical fidelity without wall boundaries \citep{berti2008,berti2010,balci2011,gupta2017,plan2017,pandit2026}. In the Stokes cellular configuration, a steady sinusoidal body force drives a lattice of counter-rotating vortex cells that is invariant under $x$--$y$ coordinate exchange, allowing polymer stretching along stagnation-point separatrices, transition from symmetric laminar arrays to chaotic filamentary structures, and the collective interaction of multiple vortex cells to be examined cleanly \citep{gupta2019,dzanic2022periodicity}. Because inertia is absent, any numerical perturbation to the polymer-stress divergence enters the instantaneous Stokes force balance directly. Previous studies of viscoelastic cellular flows have shown that global artificial diffusion spreads polymer stress into vorticity-dominated cell interiors and disrupts the forced cellular pattern \citep{gupta2019}. Confining diffusion to regions of large conformation gradients via modified artificial diffusivity (MAD) better preserves the background cells in FENE-P simulations \citep{dzanic2022mad}, yet local diffusion under a Cholesky-log discretisation still deforms the vortex array and shifts kinetic-energy fluctuations to lower frequencies \citep{yerasi2024}. Much of the subsequent diffusion-free benchmark literature has centred on the moderate-elasticity condition $\Wi=10$, where numerical integration without explicit stress diffusion remains tractable yet competing formulations already diverge. Specifically, \citet{yerasi2024} found that at $\Wi=10$ Cholesky-log maintained an ordered Oldroyd-B cellular array whereas SSR produced a disordered, cell-deforming chaotic state—a discrepancy attributed to SSR violating the model determinant bound at the tested resolution. However, in high-resolution finite-volume simulations at $\Wi=10$ in which the determinant bound was satisfied, \citet{campana2026} observed that neither LCR nor SSR reproduced the ordered Cholesky-log organisation reported by \citet{yerasi2024}, yielding disordered chaotic dynamics instead. These conflicting results leave two basic questions open: first, whether the disparate large-scale states produced by algebraically equivalent SPD schemes around $\Wi\approx 10$ reflect genuine physical sensitivity or hidden discretisation biases intrinsic to coordinate-fixed tensor representations; and second, how diffusion-free cellular flows behave when $\Wi$ is pushed well beyond the moderate $\Wi\approx 10$ regime accessible in earlier studies.

To address these questions without adding artificial diffusion, we propose a local principal-frame conformation formulation (PFCF) whose central idea is to align spatial discretisation with the local geometry of polymer deformation rather than with fixed grid axes or coordinate-ordered factorisations. Building upon the eigenstructure-guided philosophy of our earlier tensor-based interpolation method \citep{zhang2023}, which improved invariant accuracy over Cartesian component-wise schemes, PFCF overcomes the mismatch between interpolated eigenvalues/orientations and evolved Cartesian components by unifying the interpolated and evolved variables directly in terms of $\bC$ itself within a shared local principal basis. Because an orthogonal change of basis is linear and preserves tensor symmetry, conducting bounded flux reconstruction in this locally adapted frame approximates boundedness along the principal stretching eigenvalues while retaining discrete flux conservation and symmetry between the $x$ and $y$ directions. To test this formulation and resolve the discrepancy among existing SPD schemes, we carry out a systematic numerical investigation: we first compare diffusion-free PFCF against the standard Cholesky-log formulation under identical Stokes and advection operators at the benchmark $\Wi=10$; we next extend the paired comparison into the steady laminar and transitional regimes ($\Wi=1$--$6$) to separate discretisation-induced artefacts from nonlinear elastic chaos; we then conduct a controlled diagnostic test contrasting lower- and upper-triangular Cholesky-log variants at $\Wi=5$ to pinpoint the algebraic role of triangular factor ordering relative to the grid axes; and finally, we push diffusion-free PFCF simulations up to $\Wi=100$ on an enlarged domain over long integration times to characterise cellular-driven elastic turbulence far beyond the conventional moderate-$\Wi$ regime.

The remainder of the paper is organised as follows. In \S\,2, we present the governing equations, the lower- and upper-triangular Cholesky-log formulations, the details of PFCF and the common numerical setup. Section~3 examines the reference comparison at $\Wi=10$ (\S\,3.1), documents the laminar and transitional paired cases for $\Wi=1$--$6$ (\S\,3.2), isolates the algebraic source of directional bias via the controlled lower/upper-triangular comparison at $\Wi=5$ (\S\,3.3) and explores diffusion-free PFCF dynamics up to $\Wi=100$ (\S\,3.4). Conclusions are summarised in \S\,4.

\section{Governing equations and numerical methods}

This section presents the governing equations, the lower- and upper-triangular Cholesky-log formulations, the local principal-frame conformation formulation (PFCF), and the common temporal and spatial discretisations shared by both formulations. All simulations are performed without artificial conformation diffusion.

\subsection{Governing equations}

We consider an incompressible dilute polymer solution in a two-dimensional, periodically forced cellular flow. The continuity and Stokes momentum equations are
\begin{align}
\nabla\cdot\bu &= 0, \label{eq:continuity}\\
0 &= -\nabla p+\nu_s\nabla^2\bu+\nabla\cdot\btau_p+\boldsymbol{f}, \label{eq:momentum}
\end{align}
where $\bu=(u,v)$ is the velocity, $p$ is the pressure, $\nu_s$ is the solvent kinematic viscosity, $\btau_p$ is the polymer stress and $\boldsymbol{f}$ is the steady body force. Defining the vorticity $\omega=\partial_x v-\partial_y u$ and introducing the streamfunction $\psi$ through $u=-\partial_y\psi$ and $v=\partial_x\psi$, taking the curl of (\ref{eq:momentum}) eliminates the pressure and gives the vorticity--streamfunction system
\begin{align}
0&=\nu_s\nabla^2\omega+\nabla\times(\nabla\cdot\btau_p)+\nabla\times\boldsymbol{f}, \label{eq:vorticity}\\
\nabla^2\psi&=\omega,\qquad
\bu=\left(-\frac{\partial\psi}{\partial y},\frac{\partial\psi}{\partial x}\right). \label{eq:streamfunction}
\end{align}

The body force is specified as
\begin{equation}
\boldsymbol{f}=f_0(-\sin Ky,\sin Kx), \label{eq:forcing}
\end{equation}
where $K$ is the forcing wavenumber and $f_0$ is its amplitude. The characteristic length, velocity and turnover time are, respectively,
\begin{equation}
L=K^{-1},\qquad U=\frac{f_0}{\nu_s K^2},\qquad T=\frac{\nu_s K}{f_0}. \label{eq:scales}
\end{equation}

The polymer stress is given by the two-dimensional FENE-P model,
\begin{equation}
\btau_p=\frac{\eta_p}{\lambda}\left[f(\bC)\bC-\bI\right],
\qquad
f(\bC)=\frac{b-2}{b-\tr\bC}, \label{eq:fene-p}
\end{equation}
where $\bC$ is the conformation tensor, $\eta_p$ is the polymer contribution to the zero-shear viscosity, $\lambda$ is the polymer relaxation time, $\bI$ is the identity tensor and $b$ is the finite-extensibility parameter. The conformation tensor evolves according to
\begin{equation}
\frac{\partial\bC}{\partial t}+\bu\cdot\nabla\bC
=\nabla\bu\cdot\bC+\bC\cdot(\nabla\bu)^T
-\frac{1}{\lambda}\left[f(\bC)\bC-\bI\right]. \label{eq:conformation}
\end{equation}
The Weissenberg number is defined as $\Wi=\lambda/T$. Physically admissible states satisfy $\bC=\bC^T>0$ and $\tr\bC<b$.

\subsection{Cholesky-log formulation}

As a reference positivity-preserving scheme, we follow \citet{yerasi2024} \citep[see also][]{vaithianathan2003} and reformulate (\ref{eq:conformation}) in terms of the scaled conformation tensor $\bJ=f(\bC)\bC$. Differentiating $\bJ=f(\bC)\bC$ along fluid trajectories and using (\ref{eq:fene-p})--(\ref{eq:conformation}) yields the evolution equation for $\bJ$,
\begin{equation}
\frac{\partial\bJ}{\partial t}+\bu\cdot\nabla\bJ
=\nabla\bu\cdot\bJ+\bJ\cdot(\nabla\bu)^T
+\alpha\,\bJ-\frac{f}{\lambda}(\bJ-\bI), \label{eq:J-evolution}
\end{equation}
where $f\equiv f(\bC)$ and the scalar factor $\alpha\equiv f^{-1}(\partial_t f+\bu\cdot\nabla f)$ is given by
\begin{equation}
\alpha=\frac{1}{b-2}\left[2\,\tr(\nabla\bu\cdot\bJ)-\frac{f}{\lambda}(\tr\bJ-2)\right]. \label{eq:J-alpha}
\end{equation}
From $\bJ=f(\bC)\bC$ and (\ref{eq:fene-p}), the trace, Peterlin function and conformation tensor are recovered algebraically as
\begin{equation}
\tr\bC=\frac{b\,\tr\bJ}{b-2+\tr\bJ},\qquad
f=\frac{b-2+\tr\bJ}{b},\qquad
\bC=\frac{\bJ}{f}. \label{eq:recover-C}
\end{equation}

In the standard lower-triangular Cholesky-log formulation, $\bJ$ is factored as
\begin{equation}
\bJ=\bL\bL^T,\qquad
\bL=
\begin{pmatrix}
L_{11} & 0\\
L_{21} & L_{22}
\end{pmatrix},
\qquad L_{11}>0,\quad L_{22}>0, \label{eq:cholesky}
\end{equation}
so that the components of $\bJ$ are
\begin{equation}
J_{11}=L_{11}^2,\qquad
J_{22}=L_{21}^2+L_{22}^2,\qquad
J_{12}=L_{11}L_{21}. \label{eq:J-components}
\end{equation}
The evolved variables are
\begin{equation}
q_1=\ln L_{11},\qquad q_2=L_{21},\qquad q_3=\ln L_{22}. \label{eq:cholesky-vars}
\end{equation}
Substituting $\bJ=\bL\bL^T$ into (\ref{eq:J-evolution}) and applying the chain rule gives the two-dimensional lower-triangular Cholesky-log transport equations \citep{vaithianathan2003,yerasi2024}:
\begin{subequations}
\label{eq:cholesky-lower-pde}
\begin{align}
\frac{\partial q_1}{\partial t}+\bu\cdot\nabla q_1
&=\partial_x u+\frac{L_{21}}{L_{11}}\partial_y u
+\frac{\alpha}{2}-\frac{f}{2\lambda}\left(1-L_{11}^{-2}\right), \\
\frac{\partial q_2}{\partial t}+\bu\cdot\nabla q_2
&=L_{11}\partial_x v+L_{21}\partial_y v+\frac{L_{22}^2}{L_{11}}\partial_y u
+\frac{\alpha}{2}L_{21}-\frac{f}{2\lambda}L_{21}\left(1+L_{11}^{-2}\right), \\
\frac{\partial q_3}{\partial t}+\bu\cdot\nabla q_3
&=\partial_y v-\frac{L_{21}}{L_{11}}\partial_y u
+\frac{\alpha}{2}-\frac{f}{2\lambda}\left[1-\frac{1+(L_{21}/L_{11})^2}{L_{22}^2}\right],
\end{align}
\end{subequations}
where $L_{11}=\exp(q_1)$, $L_{21}=q_2$, $L_{22}=\exp(q_3)$, and $\tr(\nabla\bu\cdot\bJ)=J_{11}\partial_x u+J_{12}(\partial_x v+\partial_y u)+J_{22}\partial_y v$ in (\ref{eq:J-alpha}).

To facilitate the controlled symmetry comparison in \S\,3.3, we also formulate the coordinate-swapped upper-triangular counterpart, $\bJ=\bU\bU^T$, where
\begin{equation}
\bU=
\begin{pmatrix}
U_{11} & U_{12}\\
0 & U_{22}
\end{pmatrix},
\qquad U_{11}>0,\quad U_{22}>0, \label{eq:cholesky-upper}
\end{equation}
giving
\begin{equation}
J_{11}=U_{11}^2+U_{12}^2,\qquad
J_{22}=U_{22}^2,\qquad
J_{12}=U_{12}U_{22}. \label{eq:J-upper-components}
\end{equation}
Evolving $\tilde{q}_1=\ln U_{11}$, $\tilde{q}_2=U_{12}$ and $\tilde{q}_3=\ln U_{22}$ yields the coordinate-exchanged system:
\begin{subequations}
\label{eq:cholesky-upper-pde}
\begin{align}
\frac{\partial \tilde{q}_3}{\partial t}+\bu\cdot\nabla \tilde{q}_3
&=\partial_y v+\frac{U_{12}}{U_{22}}\partial_x v
+\frac{\alpha}{2}-\frac{f}{2\lambda}\left(1-U_{22}^{-2}\right), \\
\frac{\partial \tilde{q}_2}{\partial t}+\bu\cdot\nabla \tilde{q}_2
&=U_{22}\partial_y u+U_{12}\partial_x u+\frac{U_{11}^2}{U_{22}}\partial_x v
+\frac{\alpha}{2}U_{12}-\frac{f}{2\lambda}U_{12}\left(1+U_{22}^{-2}\right), \\
\frac{\partial \tilde{q}_1}{\partial t}+\bu\cdot\nabla \tilde{q}_1
&=\partial_x u-\frac{U_{12}}{U_{22}}\partial_x v
+\frac{\alpha}{2}-\frac{f}{2\lambda}\left[1-\frac{1+(U_{12}/U_{22})^2}{U_{11}^2}\right].
\end{align}
\end{subequations}

Comparing (\ref{eq:J-components}) and (\ref{eq:cholesky-lower-pde}) with (\ref{eq:J-upper-components}) and (\ref{eq:cholesky-upper-pde}) highlights how a fixed triangular factorisation assigns unequal algebraic roles to the $x$ and $y$ directions. In the lower-triangular system, $J_{xx}=J_{11}=L_{11}^2$ is governed by a single factor and $\partial_y u$ enters all three equations asymmetrically relative to $\partial_x v$, whereas $J_{yy}=J_{22}=L_{21}^2+L_{22}^2$ is a mixed sum. In the upper-triangular system, these roles are reversed. Consequently, component-wise spatial reconstruction of $(q_1,q_2,q_3)$ on a fixed Cartesian grid does not commute with $x$--$y$ coordinate exchange and can introduce a directional bias. The upper-triangular counterpart provides a diagnostic in \S\,3.3: if the bias originates from this fixed factor hierarchy, swapping from $\bL$ to $\bU$ is expected to invert the directional preference while leaving the continuous constitutive model unchanged.

\subsection{Local principal-frame conformation formulation}

In the global Cartesian frame, $\bC$ is generally non-diagonal, so component-wise bounded reconstruction applied directly to global Cartesian entries $(C_{11},C_{12},C_{22})$ ignores the principal directions of polymer deformation and can generate spurious oscillations and negative eigenvalues. Rather than introducing nonlinear Cholesky or logarithmic variable transformations that alter the transport structure and break coordinate symmetry, PFCF retains the physical conformation tensor $\bC$ itself as the state variable while conducting interface flux reconstruction in a shared local principal frame.

First, at each grid node $(i,j)$, a symmetric eigendecomposition is performed on the stage conformation tensor $\bC_{i,j}$:
\begin{equation}
\label{eq:eigendecomp}
\begin{gathered}
    \bC_{i,j} = \bQ_{i,j} \bLambda_{i,j} \bQ_{i,j}^T, \\[2pt]
    \bQ_{i,j} = \begin{bmatrix} \cos\theta_{i,j} & -\sin\theta_{i,j} \\ \sin\theta_{i,j} & \cos\theta_{i,j} \end{bmatrix}, \quad
    \bLambda_{i,j} = \operatorname{diag}(\lambda_1, \lambda_2),
\end{gathered}
\end{equation}
where $\bQ_{i,j}$ is orthogonal, $\bLambda_{i,j}$ is the diagonal matrix of eigenvalues and $\theta_{i,j}$ is the rotation angle of the local principal frame relative to the global Cartesian axes.

To avoid differentiating the orthonormal basis, the nodal frame $\bQ_{i,j}$ is evaluated from the current stage state and held fixed during the evaluation of the stage tendency at node $(i,j)$. Defining the locally projected field
\begin{equation}
\label{eq:local-C}
    \bC_{i,j}^{\mathrm{loc}}(\boldsymbol{x},t)
    \equiv \bQ_{i,j}^T \bC(\boldsymbol{x},t) \bQ_{i,j}
\end{equation}
with frozen $\bQ_{i,j}$, and writing $\bG=\nabla\bu$ and $\bG_{i,j}^{\mathrm{loc}}=\bQ_{i,j}^T\bG\bQ_{i,j}$, the projected constitutive equation reads
\begin{equation}
\label{eq:local-conformation}
    \frac{\partial \bC_{i,j}^{\mathrm{loc}}}{\partial t}
    + \bu\cdot\nabla\bC_{i,j}^{\mathrm{loc}}
    = \bG_{i,j}^{\mathrm{loc}}\bC_{i,j}^{\mathrm{loc}}
    +\bC_{i,j}^{\mathrm{loc}}(\bG_{i,j}^{\mathrm{loc}})^T
    -\frac{1}{\lambda}\left[
    f(\bC_{i,j}^{\mathrm{loc}})\bC_{i,j}^{\mathrm{loc}}-\bI\right],
\end{equation}
where $\bu$ remains represented in the global frame and $f(\bC_{i,j}^{\mathrm{loc}})=f(\bC)$ by invariance of the trace.

Conceptually, advancing (\ref{eq:local-conformation}) directly at node $(i,j)$ would require reconstructing all four surrounding cell interfaces in that node's own principal frame $\bQ_{i,j}$. However, because neighbouring nodes generally possess distinct principal frames, each shared interface would then be reconstructed twice in different bases, resulting in mismatched fluxes across the two sides of a cell face, breaking discrete flux conservation and increasing computational cost. To preserve discrete conservation while retaining the principal-axis representation, PFCF instead assigns a single symmetric shared frame to each interface from the upwind node. Specifically, for the $x$-interface $(i+1/2,j)$,
\begin{equation}
\label{eq:interface-frame}
    \bQ_{i+1/2,j} = \begin{cases}
    \bQ_{i,j}, & u_{i+1/2,j} \ge 0, \\
    \bQ_{i+1,j}, & u_{i+1/2,j} < 0.
    \end{cases}
\end{equation}
Every tensor on the reconstruction stencil is projected onto this shared interface frame:
\begin{equation}
\label{eq:interface-projection}
    \bar{\bC}_{k,j}^{i+1/2} = \bQ_{i+1/2,j}^T \, \bC_{k,j} \, \bQ_{i+1/2,j}.
\end{equation}
In this local frame, the diagonal entries $\bar{C}_{11}$ and $\bar{C}_{22}$ align with the upwind principal stretching directions and closely approximate the local eigenvalues where the principal axes vary smoothly, while the off-diagonal entry $\bar{C}_{12}$ captures local rotational misalignment across the stencil.

Because $\nabla\cdot\bu=0$, the advective term $\bu\cdot\nabla\bC$ equals the conservative flux divergence $\nabla\cdot(\bu\bC)$. Moreover, since $u$ and $v$ are scalar advection speeds along the grid directions, the interface projection commutes with the scalar velocity factor, $\bQ_{i+1/2,j}^T(u\bC)\bQ_{i+1/2,j}=u\,\bar{\bC}^{i+1/2}$. Applying the scalar WENO3/LLF flux reconstruction (\S\,2.4) independently to the three components $(\bar{C}_{11},\bar{C}_{12},\bar{C}_{22})$ of $\bar{\bC}_{k,j}^{i+1/2}$ yields the unique local $x$-flux tensor $\mathcal{F}_{i+1/2,j}^{\mathrm{loc}}$. While this local interface flux could in principle be re-projected into the individual nodal frames $\bQ_{i,j}$ and $\bQ_{i+1,j}$ to evaluate the advection term in (\ref{eq:local-conformation}) directly, doing so would introduce redundant per-node frame transformations at every face. Instead, it is simpler and computationally more efficient to rotate the single interface flux back to the global frame,
\begin{equation}
\label{eq:flux-back}
    \mathcal{F}_{i+1/2,j} = \bQ_{i+1/2,j} \, \mathcal{F}_{i+1/2,j}^{\mathrm{loc}} \, \bQ_{i+1/2,j}^T,
\end{equation}
and assemble the conservative balance directly in the global frame. The $y$-interfaces $(i,j+1/2)$ are treated analogously using $v_{i,j+1/2}$ and $\bQ_{i,j+1/2}$ to obtain the unique global $y$-flux $\mathcal{G}_{i,j+1/2}$.

The resulting semi-discrete conservative balance at node $(i,j)$ is
\begin{equation}
\label{eq:global-balance}
    \frac{\partial \bC_{i,j}}{\partial t}
    +\frac{\mathcal{F}_{i+1/2,j}-\mathcal{F}_{i-1/2,j}}{\Delta x}
    +\frac{\mathcal{G}_{i,j+1/2}-\mathcal{G}_{i,j-1/2}}{\Delta y}
    =\mathbf{RHS}_{i,j},
\end{equation}
where $\mathbf{RHS}_{i,j}$ collects the flow--conformation interaction and FENE-P relaxation terms on the right-hand side of (\ref{eq:conformation}). Projecting (\ref{eq:global-balance}) onto the frozen nodal principal frame $\bQ_{i,j}$ gives
\begin{equation}
\label{eq:local-balance}
\begin{aligned}
    \frac{\partial \bC_{i,j}^{\mathrm{loc}}}{\partial t} &+ \frac{1}{\Delta x} \left( \bQ_{i,j}^T \mathcal{F}_{i+1/2,j} \bQ_{i,j} - \bQ_{i,j}^T \mathcal{F}_{i-1/2,j} \bQ_{i,j} \right) \\
    &+ \frac{1}{\Delta y} \left( \bQ_{i,j}^T \mathcal{G}_{i,j+1/2} \bQ_{i,j} - \bQ_{i,j}^T \mathcal{G}_{i,j-1/2} \bQ_{i,j} \right)
    = \mathbf{RHS}_{i,j}^{\mathrm{loc}},
\end{aligned}
\end{equation}
where $\mathbf{RHS}_{i,j}^{\mathrm{loc}} = \bQ_{i,j}^T\mathbf{RHS}_{i,j}\bQ_{i,j}$. For the semi-discrete stage tendency with frozen $\bQ_{i,j}$, assembling (\ref{eq:global-balance}) in the global frame is algebraically equivalent to advancing $\bC_{i,j}^{\mathrm{loc}}$ via (\ref{eq:local-conformation}) and rotating the tendency back via $\bQ_{i,j}(\partial_t\bC_{i,j}^{\mathrm{loc}})\bQ_{i,j}^T$, while avoiding explicit differentiation of $\bQ$ in space or time.

This equivalence clarifies the numerical strengths of the upwind-frame design. First, by selecting a single upwind frame per interface and assembling in the global frame, PFCF achieves discrete flux conservation and low computational overhead while providing an approximate unification of the interpolated and updated variables: at the upwind node the interface frame coincides with $\bQ_{i,j}$, and across smoothly varying principal directions ($\bQ_{i\pm 1/2,j}\approx\bQ_{i,j}$) both the reconstructed variables $(\bar{C}_{11},\bar{C}_{12},\bar{C}_{22})$ and the effectively updated nodal tensor $\bC_{i,j}^{\mathrm{loc}}$ reside in nearly the same principal frame. This addresses the variable mismatch present in \citet{zhang2023}, while advancing the full symmetric tensor naturally accommodates smooth frame rotation across adjacent cells. Second, because the diagonal entries $(\bar{C}_{11},\bar{C}_{22})$ in the local frame closely approximate the local eigenvalues, applying essentially non-oscillatory (WENO3) reconstruction in this frame acts approximately as bounded interpolation of the principal eigenvalues. Combined with the spectrum-preserving property of orthogonal rotations and the close alignment between interpolated and updated variables, PFCF helps maintain the symmetric positive definiteness (SPD) of $\bC$ without relying on nonlinear matrix factorisations or artificial diffusion, while treating the $x$ and $y$ directions symmetrically at the formulation level, which helps avoid structural directional bias in the discrete reconstruction. Positive definiteness is nonetheless monitored quantitatively in all high-$\Wi$ simulations in \S\,3 to assess this behaviour under intense polymer stretching.

\subsection{Time integration and common spatial discretisation}

Following \citet{yerasi2024}, both conformation formulations are integrated in time using an explicit second-order Runge--Kutta (RK2) scheme and share the same fourth-order central finite-difference / FFT Stokes momentum solver (while employing a common WENO3/LLF routine, rather than the Kurganov--Tadmor scheme, for conformation advection). At each RK2 substage, the current conformation tensor determines the polymer stress $\btau_p$ in physical space, from which the instantaneous Stokes system (\ref{eq:vorticity})--(\ref{eq:streamfunction}) is solved to obtain the velocity $\bu$ and velocity gradient $\nabla\bu$ required by the constitutive equations.

Specifically, defining the standard fourth-order central finite-difference operators on the uniform periodic grid as
\begin{equation}
\begin{aligned}
\left(D_x^{(4)}\phi\right)_{i,j}
&=\frac{-\phi_{i+2,j}+8\phi_{i+1,j}-8\phi_{i-1,j}+\phi_{i-2,j}}{12\Delta x}, \\
\left(D_y^{(4)}\phi\right)_{i,j}
&=\frac{-\phi_{i,j+2}+8\phi_{i,j+1}-8\phi_{i,j-1}+\phi_{i,j-2}}{12\Delta y},
\end{aligned}
\label{eq:fd4}
\end{equation}
and writing the vorticity equation (\ref{eq:vorticity}) as
\begin{equation}
\nu_s\nabla^2\omega=S_\omega,\qquad
S_\omega=-\nabla\times(\nabla\cdot\btau_p)-\nabla\times\boldsymbol{f}, \label{eq:vorticity-source}
\end{equation}
the spatial derivatives in $S_\omega$ are evaluated in physical space using (\ref{eq:fd4}) (computing $\nabla\cdot\btau_p$ and its curl sequentially). Exploiting the doubly periodic boundary conditions, the two Poisson equations in (\ref{eq:vorticity-source}) and (\ref{eq:streamfunction}) are then inverted in Fourier space via fast Fourier transforms (FFT):
\begin{equation}
\widehat{\omega}_{\boldsymbol{k}}
=\frac{\widehat{S}_{\omega,\boldsymbol{k}}}{\nu_s\widehat{\mathcal{L}}_{\boldsymbol{k}}},
\qquad
\widehat{\psi}_{\boldsymbol{k}}
=\frac{\widehat{\omega}_{\boldsymbol{k}}}{\widehat{\mathcal{L}}_{\boldsymbol{k}}},
\qquad \boldsymbol{k}\ne\boldsymbol{0}, \label{eq:fft-solve}
\end{equation}
where $\widehat{\mathcal{L}}_{\boldsymbol{k}}=-(k_x^2+k_y^2)$ and the $\boldsymbol{k}=\boldsymbol{0}$ modes vanish by the zero-mean constraints on $\omega$ and $\psi$. After transforming $\widehat{\psi}_{\boldsymbol{k}}$ back to physical space, the velocity field and its spatial derivatives are reconstructed using the same fourth-order central finite-difference operators (\ref{eq:fd4}):
\begin{equation}
u_{i,j}=-\left(D_y^{(4)}\psi\right)_{i,j},\qquad
v_{i,j}=\left(D_x^{(4)}\psi\right)_{i,j}, \label{eq:vel-fd4}
\end{equation}
and
\begin{equation}
\begin{aligned}
(\partial_x u)_{i,j}&=\left(D_x^{(4)}u\right)_{i,j},\qquad
(\partial_y u)_{i,j}=\left(D_y^{(4)}u\right)_{i,j}, \\
(\partial_x v)_{i,j}&=\left(D_x^{(4)}v\right)_{i,j},\qquad
(\partial_y v)_{i,j}=\left(D_y^{(4)}v\right)_{i,j}.
\end{aligned}
\label{eq:velgrad-fd4}
\end{equation}

For conformation advection, both formulations employ the same scalar WENO3/LLF flux reconstruction routine, applied to $(q_1,q_2,q_3)$ (or $(\tilde{q}_1,\tilde{q}_2,\tilde{q}_3)$) in the fixed global Cartesian frame for Cholesky-log and to $(\bar{C}_{11},\bar{C}_{12},\bar{C}_{22})$ in the shared local interface frame for PFCF. For a scalar state $z$ and directional advection velocity $a$ ($a=u$ at an $x$-interface and $a=v$ at a $y$-interface), the physical flux is $g=az$ and the local Lax--Friedrichs (LLF) split fluxes are
\begin{equation}
g^\pm=\frac{1}{2}\left(g\pm\alpha_{\mathrm{LLF}} z\right), \label{eq:llf}
\end{equation}
where $\alpha_{\mathrm{LLF}}$ is a local upper bound on $|a|$ over the reconstruction stencil. At an $x$-interface $(i+1/2,j)$, $g^+$ is reconstructed using the left-biased three-point WENO3 stencil $\{i-1,i,i+1\}$ and $g^-$ using the right-biased stencil $\{i,i+1,i+2\}$ \citep{jiang1996}, and the two values are summed to form the interface flux (with $y$-interfaces treated analogously).

\subsection{Computational setup}

The low- and moderate-$\Wi$ comparison cases ($\Wi=1$--$10$ in \S\S\,3.1--3.3) use the doubly periodic domain $[0,2\pi]^2$ on a $256^2$ grid. The high-$\Wi$ exploration ($\Wi=50$ and $100$, together with a matched $\Wi=10$ reference in \S\,3.4) uses $[0,4\pi]^2$ on a $512^2$ grid to accommodate a larger array of vortex cells while keeping the grid spacing unchanged ($\Delta x=\Delta y=2\pi/256$). Unless stated otherwise, the physical parameters follow \citet{yerasi2024}:
\begin{equation}
K=2,\qquad f_0=0.02,\qquad \nu_s=0.05,\qquad
\eta_p=10^{-2},\qquad b=10^4. \label{eq:parameters}
\end{equation}
These parameters give $T=5$, and the relaxation time is set by $\lambda=\Wi\,T$; thus $\lambda=50$ at $\Wi=10$. The conformation field is initialised as $\bC(\boldsymbol{x},0)=\bI$, so that $\btau_p(\boldsymbol{x},0)=\mathbf{0}$, and the initial velocity field is prescribed as the corresponding analytical Newtonian laminar cellular solution $\bu(\boldsymbol{x},0)=\boldsymbol{f}/(\nu_s K^2)=U(-\sin Ky,\sin Kx)$, consistent with \citet{yerasi2024}.

Each simulation uses a fixed time step $\Delta t$ chosen to satisfy the advective CFL restriction
\begin{equation}
\Delta t\leq
\frac{C_{\mathrm{CFL}}}
{\displaystyle \max_{i,j}\left(\frac{|u_{i,j}|}{\Delta x}+\frac{|v_{i,j}|}{\Delta y}\right)}, \label{eq:cfl}
\end{equation}
where the CFL bound is fixed at $C_{\mathrm{CFL}}=0.3$, ensuring that the advective CFL number never exceeds $0.3$ in any simulation. All cases use the same fourth-order central finite-difference / FFT Stokes solver, WENO3/LLF conformation advection and explicit RK2 time marching, without artificial conformation diffusion. For each matched pair, both methods share the same grid, time step and reconstruction routine, so that differences between the paired runs arise directly from the conformation representation and reconstruction frame.

\section{Results and discussion}

The results are organised to contrast the behaviour of Cholesky-log and the proposed PFCF formulation across flow regimes and to establish the origin of their differences. First, \S\,3.1 compares both methods at the benchmark condition $\Wi=10$, showing that while Cholesky-log settles into a persistently $y$-biased state, PFCF preserves the fourfold symmetry of the forcing—first on a steady laminar plateau and then statistically within unsteady, cell-deforming elastic turbulence. To separate discretisation-induced bias from elastic instability, \S\,3.2 examines the steady laminar and early transitional regimes ($\Wi=1$--$6$), demonstrating that PFCF cleanly recovers the symmetric laminar cellular base state whereas Cholesky-log already breaks $x$--$y$ symmetry prior to transition. Section~3.3 then tests lower- against upper-triangular Cholesky-log variants to isolate the algebraic source of this bias, confirming the frame-indifferent behaviour of PFCF. Finally, \S\,3.4 demonstrates the robustness and symmetry preservation of PFCF at high elasticity up to $\Wi=100$ on the larger $[0,4\pi]^2$ domain.

\subsection{\texorpdfstring{$\Wi=10$}{Wi=10}: cellular organisation and directional symmetry breaking}

We begin at the reference condition $\Wi=10$ ($\lambda=50$) on $[0,2\pi]^2$ with $256^2$ grid points, comparing Cholesky-log and PFCF under the common diffusion-free numerical setup described in \S\,2.

\begin{figure}[t]
\centering
\includegraphics[width=\linewidth]{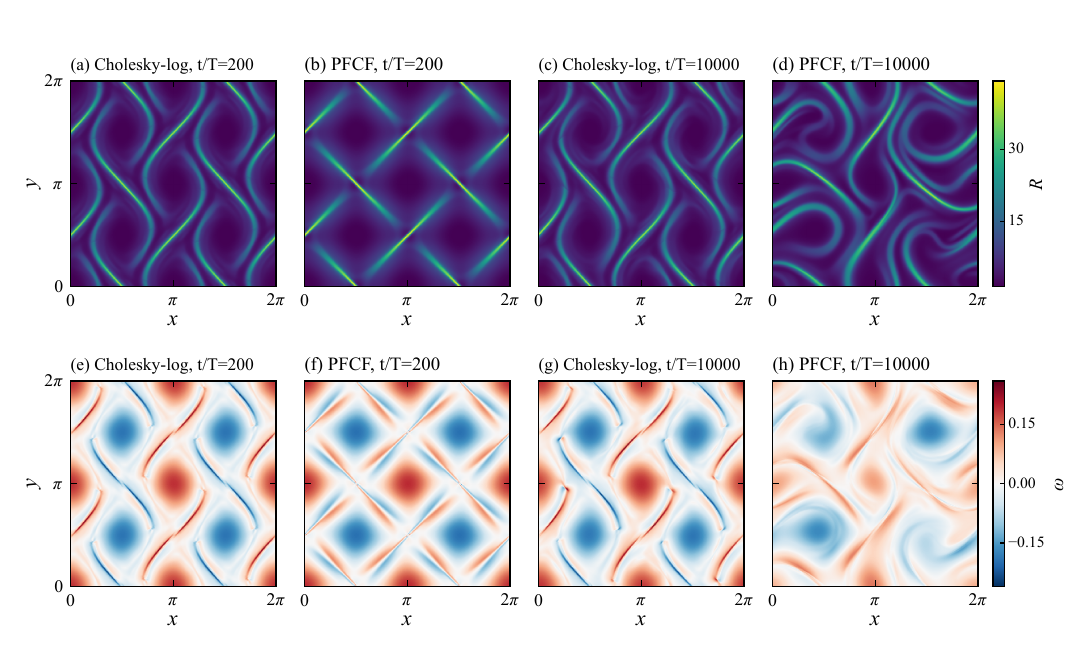}
\caption{Instantaneous fields at $\Wi=10$ for Cholesky-log and PFCF at $t/T=200$ and $10\,000$: (a--d) root-mean-square polymer extension $R=(\tr\bC)^{1/2}$; (e--h) vorticity $\omega$.}
\label{fig:1}
\end{figure}

\begin{figure}[t]
\centering
\includegraphics[width=\linewidth]{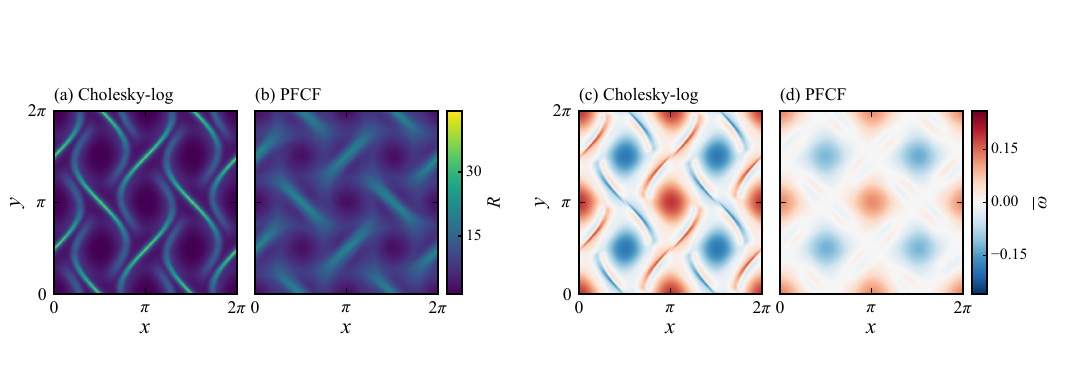}
\caption{Time-averaged fields over $t/T\in[1000,10\,000]$ at $\Wi=10$: (a,b) mean polymer extension $R$ and (c,d) mean vorticity $\overline{\omega}$ for Cholesky-log (a,c) and PFCF (b,d).}
\label{fig:2}
\end{figure}

Figure~\ref{fig:1} compares instantaneous snapshots of the root-mean-square polymer extension $R=(\tr\bC)^{1/2}$ and vorticity $\omega$ at $t/T=200$ and $10\,000$. At $t/T=200$, PFCF remains on a steady laminar plateau (shown below in figures~\ref{fig:3} and~\ref{fig:4}) and accurately preserves the fourfold symmetry of the cellular forcing, exhibiting straight diagonal high-$R$ sheets along the separatrices and four symmetric vortex pairs (panels~b,f). By contrast, Cholesky-log bypasses any symmetric laminar plateau and has already departed from the forcing symmetry by $t/T=200$: its high-$R$ sheets bend into continuous, $y$-oriented wavy ribbons and the vortex cores are visibly sheared and skewed (panels~a,e). By $t/T=10\,000$, Cholesky-log remains in essentially the same $y$-biased, wavy cellular configuration with only modest local distortion (panels~c,g). Under PFCF, however, the symmetric laminar state has lost stability: at $t/T=10\,000$ (panels~d,h), the high-$R$ sheets are folded across the domain and the vortical cells display marked spatial irregularity in size, shape, orientation and position relative to the original cellular lattice—with some cells compressed and others enlarged or displaced. This cell-deforming morphology, together with the sustained temporal fluctuations documented below, parallels the chaotic behaviour reported by \citet{yerasi2024} for the SSR and non-logarithmic Cholesky formulations, as well as recent OpenFOAM log-conformation simulations of two-dimensional cellular elastic turbulence \citep{campana2026}.

Time averaging over the developed window $t/T\in[1000,10\,000]$ sharpens the distinction between the two states (figure~\ref{fig:2}). In Cholesky-log, the flow undergoes only weak fluctuations about a nearly stationary deformed configuration without substantial cell expansion, shrinkage or drift; as a result, the time-averaged fields retain sharp, continuous $y$-oriented wavy bands in mean $R$ (panel~a) and correspondingly elongated, $y$-aligned vortical structures in $\overline{\omega}$ (panel~c). In PFCF, by contrast, large-amplitude wandering, deformation and reorientation of the vortical cells sweep the thin polymer sheets across the domain, smoothing the mean $R$ distribution into a diffuse pattern devoid of sharp filaments (panel~b) while recovering a clean, unbiased fourfold cellular symmetry in $\overline{\omega}$ (panel~d). Because both simulations integrate the same diffusion-free FENE-P model on the same grid with identical Stokes and WENO3/LLF operators, this contrast—between a persistently $y$-biased, weakly fluctuating lattice and an unsteady, statistically symmetric chaotic state—points directly to the influence of the conformation representation and reconstruction frame on the discrete stress feedback.

To quantify energetics, positive definiteness and directional symmetry, we evaluate the domain-averaged kinetic and elastic energies,
\begin{equation}
E_k(t)=\frac{1}{2}\langle u^2+v^2\rangle_\Omega,\qquad
E_e(t)=\frac{\eta_p b}{2\lambda}
\left\langle\ln\!\left(\frac{b-2}{b-\tr\bC}\right)\right\rangle_\Omega,
\label{eq:energies}
\end{equation}
where $\langle q\rangle_\Omega=|\Omega|^{-1}\int_\Omega q\,\mathrm{d}\Omega$, together with the global minimum conformation eigenvalue
\begin{equation}
\lambda_{\min}(\bC;t)=\min_{i,j}\lambda_{\min}\!\left(\bC_{i,j}(t)\right).
\label{eq:lambda-min}
\end{equation}
To examine whether each discretisation respects the directional symmetry of the forcing, we note that the cellular body force $\boldsymbol{f}(x,y)=f_0(-\sin Ky,\sin Kx)$ and the coupled Stokes--FENE-P equations are invariant under the $x$--$y$ exchange reflection $\mathcal{S}:(x,y)\mapsto(y,x)$, $(u,v)\mapsto(-v,-u)$, which leaves $\omega$ unchanged and exchanges $(C_{xx},C_{yy})\mapsto(C_{yy},C_{xx})$. Accordingly, a flow state respecting this symmetry—whether a steady laminar solution or a sufficiently converged statistically stationary chaotic state—should exhibit nearly balanced directional moments, $\langle u^2\rangle_\Omega\approx\langle v^2\rangle_\Omega$ and $\langle C_{xx}\rangle_\Omega\approx\langle C_{yy}\rangle_\Omega$. Whereas \citet{yerasi2024} tracked local cell-displacement diagnostics (comparing $\ln(\tr\bC)$ at fixed lattice points) to quantify departures from the cellular lattice, our focus here is specifically on global $x$--$y$ exchange symmetry. Because $E_k$, $E_e$ and $\tr\bC$-based measures are invariant under $x\leftrightarrow y$ exchange, they do not distinguish isotropic fluctuations from a persistent alignment along one coordinate axis. We therefore introduce the normalised axial anisotropy diagnostics
\begin{equation}
A_u(t)=\frac{\langle u^2\rangle_\Omega-\langle v^2\rangle_\Omega}
{\langle u^2\rangle_\Omega+\langle v^2\rangle_\Omega},\qquad
A_C(t)=\frac{\langle C_{xx}\rangle_\Omega-\langle C_{yy}\rangle_\Omega}
{\langle C_{xx}\rangle_\Omega+\langle C_{yy}\rangle_\Omega},
\label{eq:anisotropy}
\end{equation}
which vanish under $\mathcal{S}$-symmetry and take negative (positive) values when $y$-direction ($x$-direction) variance or polymer extension dominates.

\begin{figure}[t]
\centering
\includegraphics[width=\linewidth]{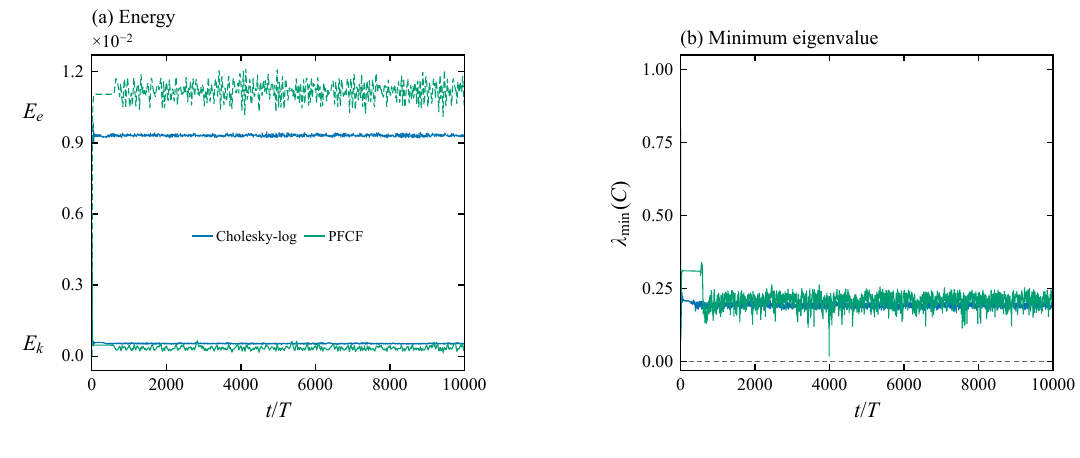}
\caption{Diagnostic time series at $\Wi=10$: (a) elastic energy $E_e$ (upper curves) and kinetic energy $E_k$ (lower curves); (b) global minimum conformation eigenvalue $\lambda_{\min}(\bC)$, with the dashed line marking zero.}
\label{fig:3}
\end{figure}

\begin{figure}[t]
\centering
\includegraphics[width=\linewidth]{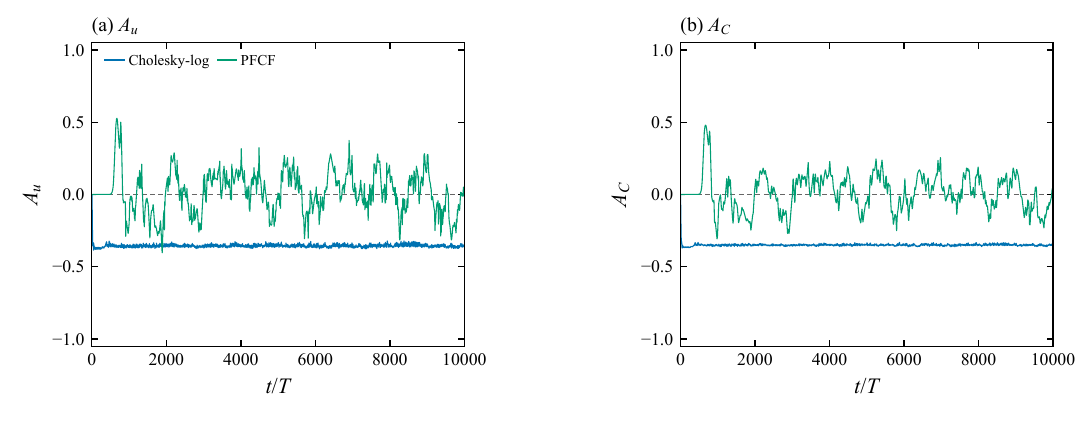}
\caption{Normalised axial anisotropy measures at $\Wi=10$: (a) velocity anisotropy $A_u$ and (b) conformation anisotropy $A_C$.}
\label{fig:4}
\end{figure}

Figures~\ref{fig:3} and~\ref{fig:4} confirm the stark dynamical contrast between the two formulations. In Cholesky-log, $E_e$ and $E_k$ settle rapidly near $0.93\times 10^{-2}$ and $0.05\times 10^{-2}$, respectively, exhibiting only very small-amplitude fluctuations throughout the run—much weaker than the chaotic excursions of PFCF and suggestive of constrained oscillations about a deformed lattice rather than vigorous large-scale chaos. Simultaneously, both $A_u$ and $A_C$ drop rapidly at early times and remain locked near $-0.36$ over the entire $10\,000T$ integration. By contrast, PFCF maintains a steady, symmetric laminar plateau ($A_u=A_C=0$ within numerical round-off) with $E_e\approx 1.1\times 10^{-2}$ until $t/T\approx 550$, when an elastic instability triggers sustained, large-amplitude fluctuations in $E_e$ and $E_k$. In this chaotic regime, $A_u$ and $A_C$ fluctuate between roughly $\pm 0.35$ with repeated zero crossings, confirming continuous cell reorientation without persistent locking to either coordinate axis.

Importantly, both methods preserve positive definiteness over the entire integration (figure~\ref{fig:3}b). Cholesky-log stays near $\lambda_{\min}(\bC)\approx 0.20$, while PFCF remains at $\lambda_{\min}(\bC)\approx 0.32$ on the laminar plateau and fluctuates positively down to $\approx 0.02$ in the chaotic regime without violating SPD. Positive definiteness alone therefore does not account for the qualitative discrepancy between the two solutions. Moreover, the fact that Cholesky-log locks into $A_u,A_C\approx -0.36$ almost immediately—and with minimal temporal fluctuation—raises a central question: does this $y$-biased configuration represent a genuine flow branch of the FENE-P system at $\Wi=10$, or a symmetry-breaking artefact introduced by the Cholesky-log discretisation? We resolve this in \S\,3.2 by tracking both methods across lower Weissenberg numbers ($\Wi=1$--$6$) spanning the laminar and transitional regimes.

\subsection{Low- and transitional-$\Wi$ cases ($\Wi=1$--$6$): symmetry preservation versus laminar bias}

To establish whether the $y$-biased state observed at $\Wi=10$ originates from nonlinear elastic chaos or from the discretisation itself, we examine paired simulations across $\Wi=1$, $3$, $5$ and $6$ ($\lambda=5$, $15$, $25$ and $30$) using the same $256^2$ grid, initial conditions and diffusion-free numerical setup described in \S\,2. At low $\Wi$, the cellular flow approaches a steady, viscosity-dominated laminar state; because the governing equations and forcing are invariant under $x$--$y$ exchange, an accurate scheme should preserve fourfold spatial symmetry with $A_u\approx 0$ and $A_C\approx 0$.

\begin{figure}[t]
\centering
\includegraphics[width=\linewidth]{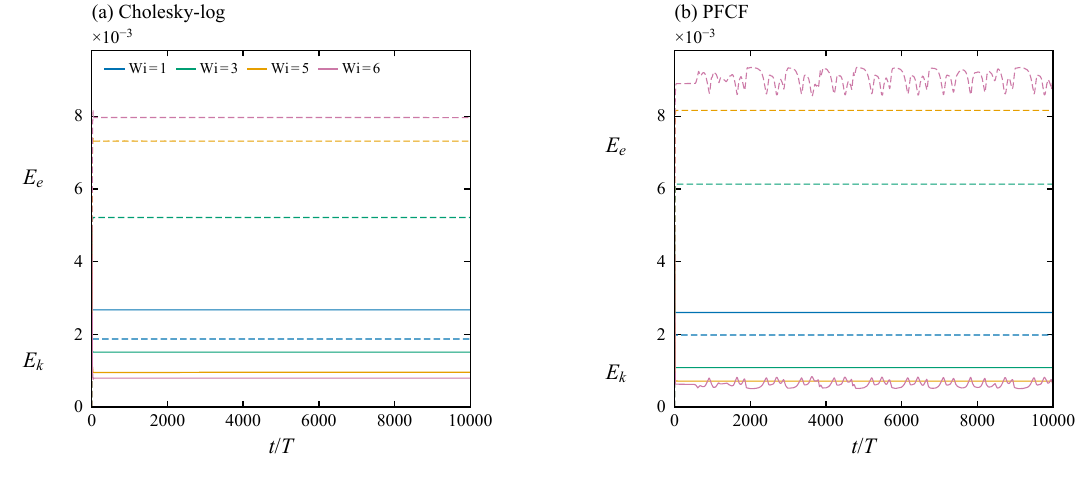}
\caption{Time series of the elastic energy $E_e$ (dashed curves) and kinetic energy $E_k$ (solid curves) at $\Wi=1$, $3$, $5$ and $6$ for (a) Cholesky-log and (b) PFCF.}
\label{fig:5}
\end{figure}

\begin{figure}[t]
\centering
\includegraphics[width=\linewidth]{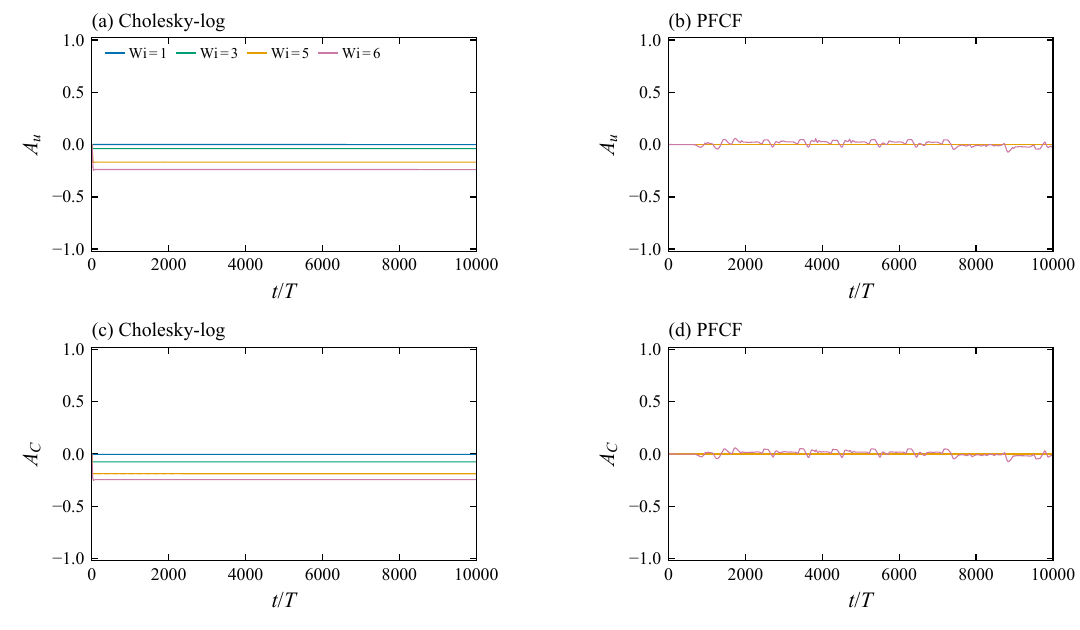}
\caption{Time series of the normalised axial anisotropy measures at $\Wi=1$, $3$, $5$ and $6$: (a,b) velocity anisotropy $A_u$ and (c,d) conformation anisotropy $A_C$ for Cholesky-log (a,c) and PFCF (b,d).}
\label{fig:6}
\end{figure}

\begin{figure}[t]
\centering
\includegraphics[width=\linewidth]{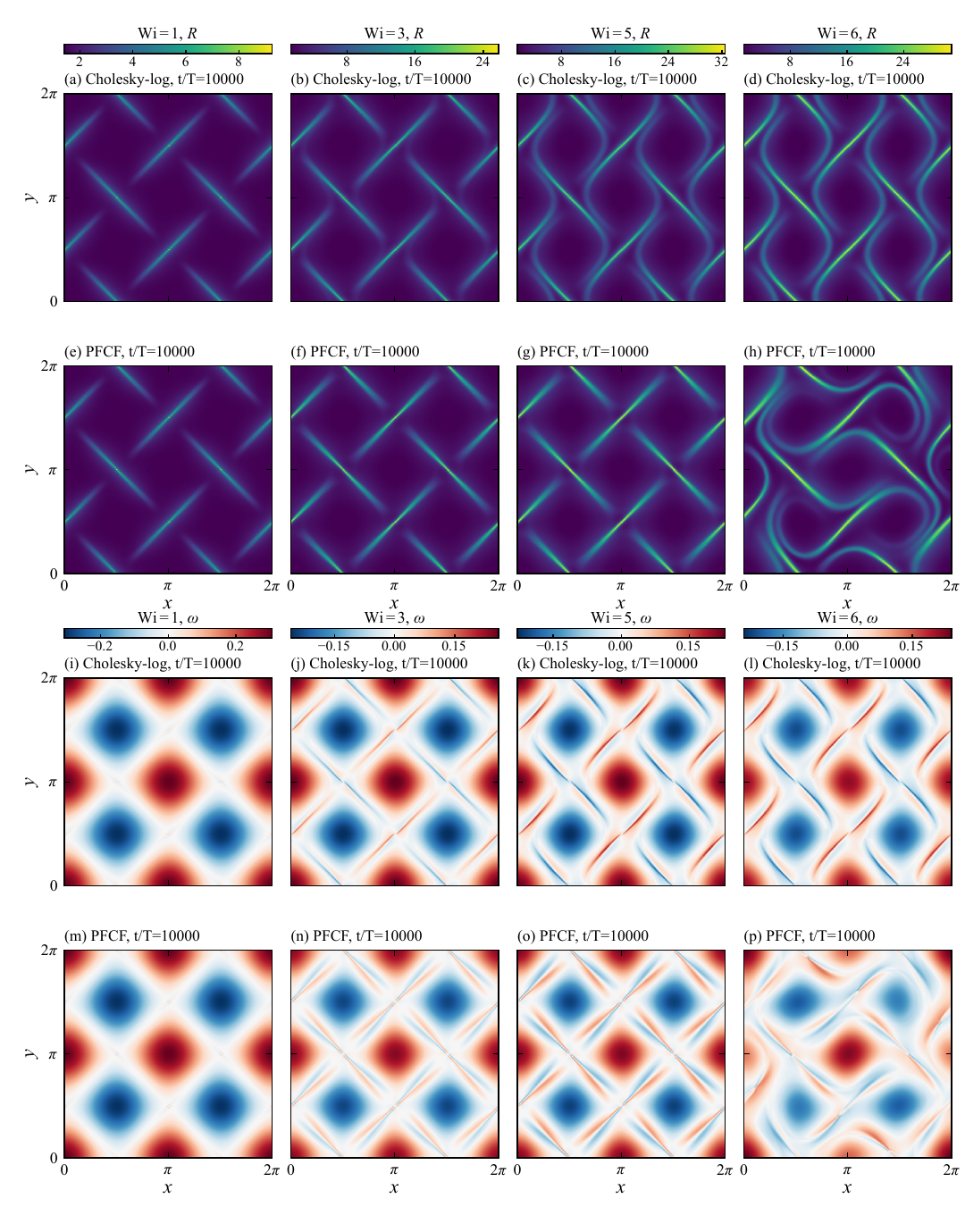}
\caption{Instantaneous fields at $t/T=10\,000$ for $\Wi=1$, $3$, $5$ and $6$: (a--h) polymer extension $R=(\tr\bC)^{1/2}$ and (i--p) vorticity $\omega$ obtained with Cholesky-log (rows~1 and~3) and PFCF (rows~2 and~4).}
\label{fig:7}
\end{figure}

\begin{figure}[t]
\centering
\includegraphics[width=\linewidth]{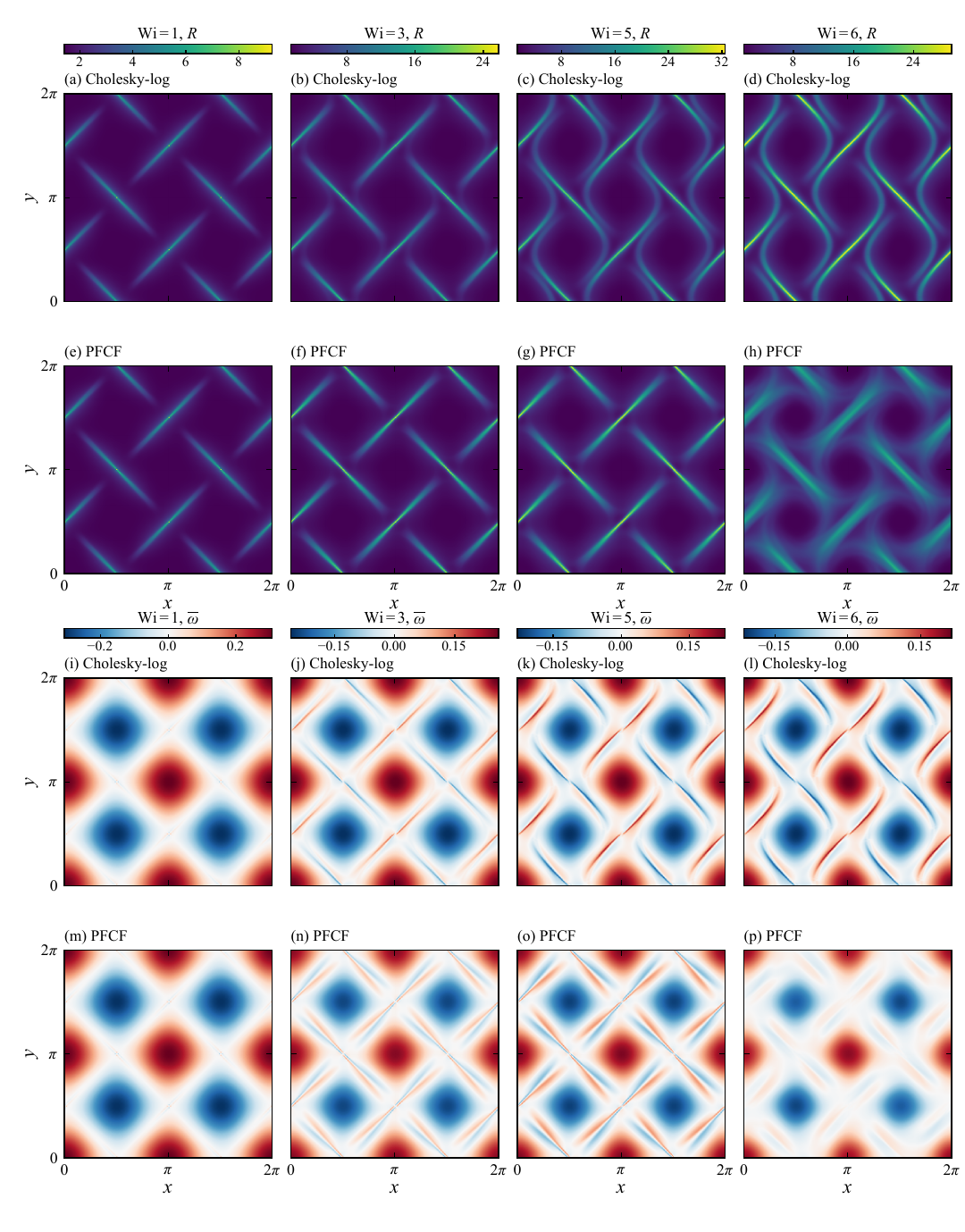}
\caption{Time-averaged fields over $t/T\in[1000,10\,000]$ for $\Wi=1$, $3$, $5$ and $6$: (a--h) mean polymer extension $R$ and (i--p) mean vorticity $\overline{\omega}$ obtained with Cholesky-log (rows~1 and~3) and PFCF (rows~2 and~4).}
\label{fig:8}
\end{figure}

\begin{figure}[t]
\centering
\includegraphics[width=\linewidth]{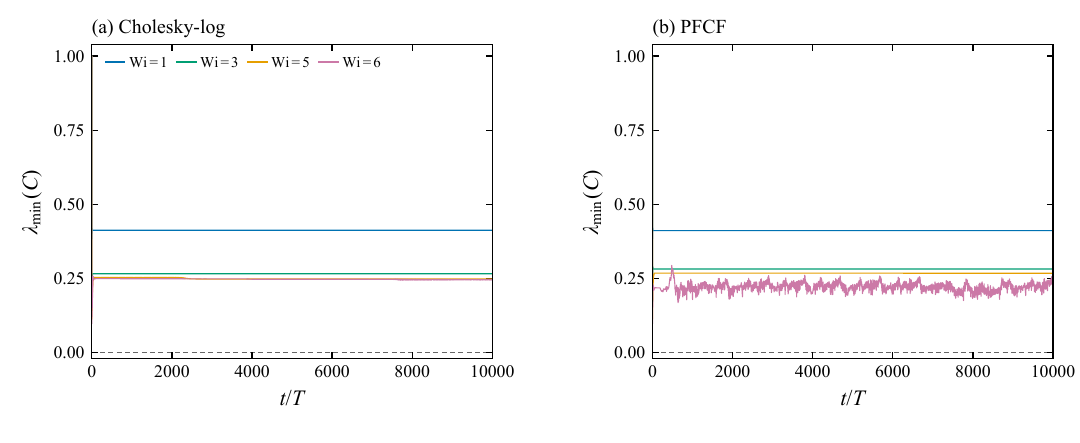}
\caption{Time series of the global minimum conformation eigenvalue $\lambda_{\min}(\bC)$ at $\Wi=1$, $3$, $5$ and $6$ for (a) Cholesky-log and (b) PFCF, with the dashed line marking zero.}
\label{fig:9}
\end{figure}

The energy and anisotropy histories in figures~\ref{fig:5} and~\ref{fig:6} expose a clear divergence already in the steady laminar regime. For $\Wi=1$, $3$ and $5$, both formulations settle rapidly onto constant energy plateaux (figure~\ref{fig:5}), confirming steady laminar behaviour. Yet their directional responses differ markedly as elasticity increases (figure~\ref{fig:6}). At $\Wi=1$, both methods remain nearly symmetric ($A_u\approx A_C\approx 0$). By $\Wi=3$ and $\Wi=5$, however, Cholesky-log develops a steady negative bias that grows in magnitude with $\Wi$, reaching $A_u\approx -0.04$ and $A_C\approx -0.07$ at $\Wi=3$, and $A_u\approx -0.17$ and $A_C\approx -0.19$ at $\Wi=5$. In sharp contrast, PFCF maintains $A_u=A_C=0$ to machine precision across the entire $10\,000T$ run for $\Wi=1$, $3$ and $5$, demonstrating that its principal-frame reconstruction preserves $x$--$y$ exchange symmetry throughout the steady laminar regime. Notice also that for $\Wi\ge 3$, PFCF yields consistently higher $E_e$ and slightly lower $E_k$ than Cholesky-log (figure~\ref{fig:5}), reflecting stronger, unskewed polymer stretching along the symmetric separatrices.

At $\Wi=6$, the two formulations diverge dynamically as well as directionally. Under PFCF, the flow remains on a symmetric steady plateau ($A_u=A_C=0$) until $t/T\approx 750$, when an elastic instability triggers sustained unsteady oscillations in $E_e$ and $E_k$ (figure~\ref{fig:5}b), accompanied by small-amplitude fluctuations of $A_u$ and $A_C$ within roughly $\pm 0.06$ with repeated zero crossings (figure~\ref{fig:6}b,d). Conversely, Cholesky-log remains virtually steady at $\Wi=6$—without entering a comparably unsteady state over the $10\,000T$ window—while its directional bias deepens further to $A_u\approx -0.24$ and $A_C\approx -0.25$ (figure~\ref{fig:6}a,c).

Figures~\ref{fig:7} and~\ref{fig:8} illustrate how these differences manifest in physical space. At $\Wi=1$, both methods produce nearly indistinguishable fourfold-symmetric diagonal $R$ sheets and cellular vortices. As $\Wi$ rises to $3$ and $5$, PFCF preserves crisp, straight diagonal polymer sheets along the cell separatrices and symmetric vorticity structures (including sharp, symmetric shear layers at $\Wi=5$), with identical instantaneous and time-averaged fields confirming steady laminar symmetry. In Cholesky-log, by contrast, the diagonal high-$R$ sheets bend progressively into continuous, $y$-oriented wavy bands and the vortex cores skew asymmetrically—already visible at $\Wi=3$ and pronounced at $\Wi=5$—even though the flow is steady and the instantaneous and time-averaged fields coincide. At $\Wi=6$, Cholesky-log stays essentially frozen in this $y$-biased wavy state (compare figures~\ref{fig:7}d,l and~\ref{fig:8}d,l), whereas PFCF captures the transition to unsteady motion: at $t/T=10\,000$ the polymer sheets fold and the vortical cells deform irregularly (figure~\ref{fig:7}h,p), while time averaging over $t/T\in[1000,10\,000]$ diffuses the mean $R$ distribution and preserves the near-fourfold symmetry of $\overline{\omega}$ (figure~\ref{fig:8}h,p).

Crucially, both formulations maintain strict positive definiteness across all four Weissenberg numbers (figure~\ref{fig:9}). In Cholesky-log, $\lambda_{\min}(\bC)$ settles onto steady positive plateaux above $0.24$; in PFCF, it remains steady above $0.26$ for $\Wi\le 5$ and fluctuates positively between approximately $0.17$ and $0.30$ at $\Wi=6$. Thus, the steady $x$--$y$ symmetry breaking in Cholesky-log cannot be attributed to a loss of SPD or to chaotic flow instability. Instead, we conjecture that as $\Wi$ increases and polymer-stress gradients sharpen near the separatrices, coordinate-biased discretisation errors in the Cholesky-log representation perturb the steady Stokes force balance and artificially select a $y$-aligned flow state. Notably, distinct large-scale flow structures arising from different positivity-preserving formulations can also be observed in the simulation results reported by \citet{yerasi2024} and \citet{campana2026}, although directional bias and exchange-symmetry breaking were not the focus of those studies. By contrast, PFCF reconstructs the conformation tensor in its local principal frame and accurately preserves both the symmetric laminar base state ($\Wi\le 5$) and an unbiased onset of elastic instability ($\Wi=6$). To verify directly whether the directional preference of Cholesky-log stems from the ordering of its triangular factorisation, \S\,3.3 conducts a controlled comparison between lower- and upper-triangular Cholesky-log variants.

\subsection{Algebraic origin of the directional bias: lower- versus upper-triangular Cholesky-log}

Sections~3.1 and~3.2 demonstrated that Cholesky-log develops a persistent $y$-aligned bias not only at $\Wi=10$ but already in the steady laminar regime ($\Wi=3$ and $5$), where nonlinear chaotic amplification is absent. The steady laminar state at $\Wi=5$ therefore provides a clean testbed to isolate the algebraic origin of this symmetry breaking. Holding the physical parameters ($\Wi=5$, $\lambda=25$), $256^2$ grid, initial conditions, time step and WENO3/LLF discretisation fixed, we compare three formulations: the standard lower-triangular Cholesky-log scheme ($\bJ=\bL\bL^T$), its coordinate-swapped upper-triangular counterpart ($\bJ=\bU\bU^T$) and PFCF.

\begin{figure}[t]
\centering
\includegraphics[width=0.52\linewidth]{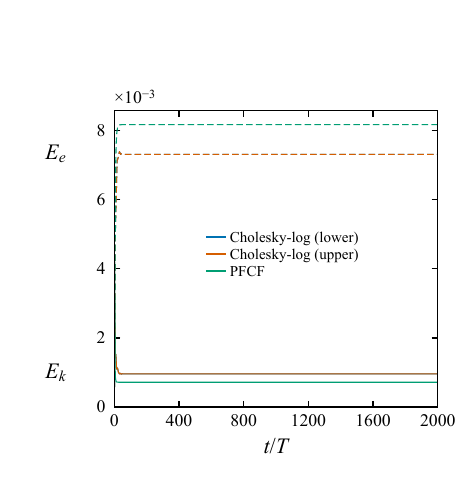}
\caption{Energy evolution during laminar start-up at $\Wi=5$ over $0\le t/T\le 2000$ for the lower-triangular Cholesky-log, upper-triangular Cholesky-log and PFCF formulations: elastic energy $E_e$ (dashed curves) and kinetic energy $E_k$ (solid curves). Note that the lower- and upper-triangular Cholesky-log curves coincide.}
\label{fig:10}
\end{figure}

\begin{figure}[t]
\centering
\includegraphics[width=\linewidth]{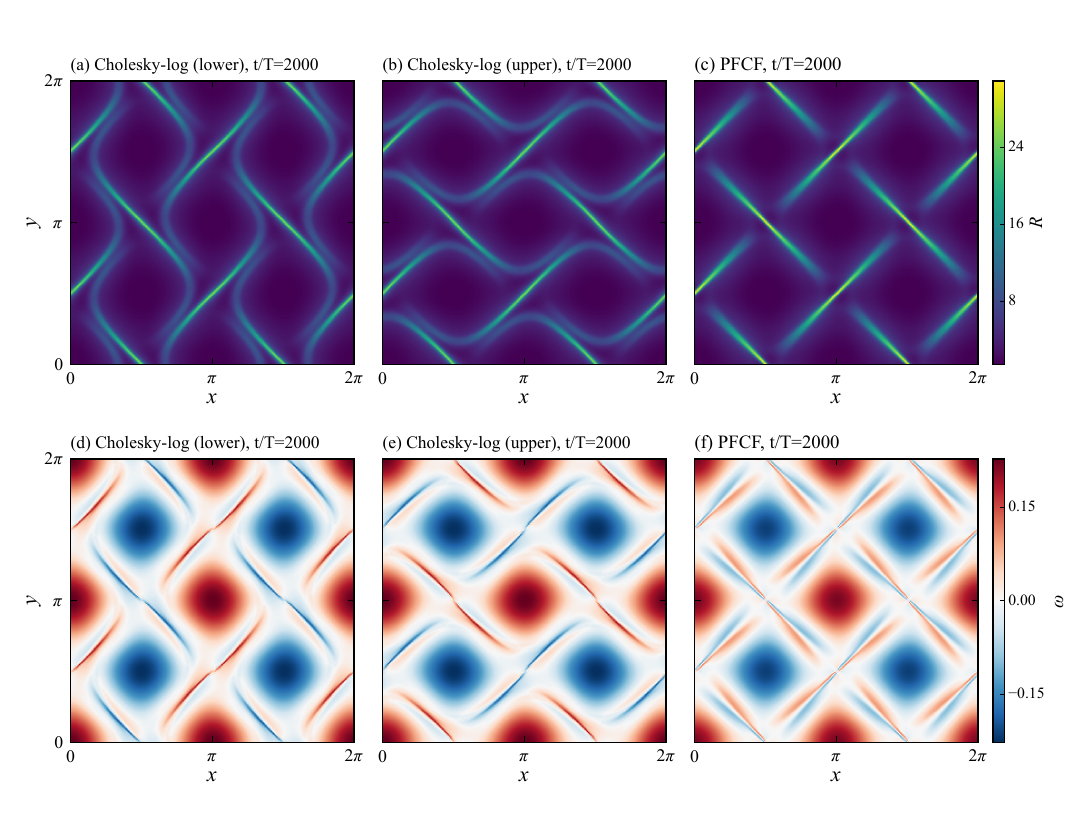}
\caption{Instantaneous fields at $t/T=2000$ under the laminar condition $\Wi=5$: (a--c) polymer extension $R=(\tr\bC)^{1/2}$ and (d--f) vorticity $\omega$ for lower-triangular Cholesky-log (a,d), upper-triangular Cholesky-log (b,e) and PFCF (c,f).}
\label{fig:11}
\end{figure}

\begin{figure}[t]
\centering
\includegraphics[width=\linewidth]{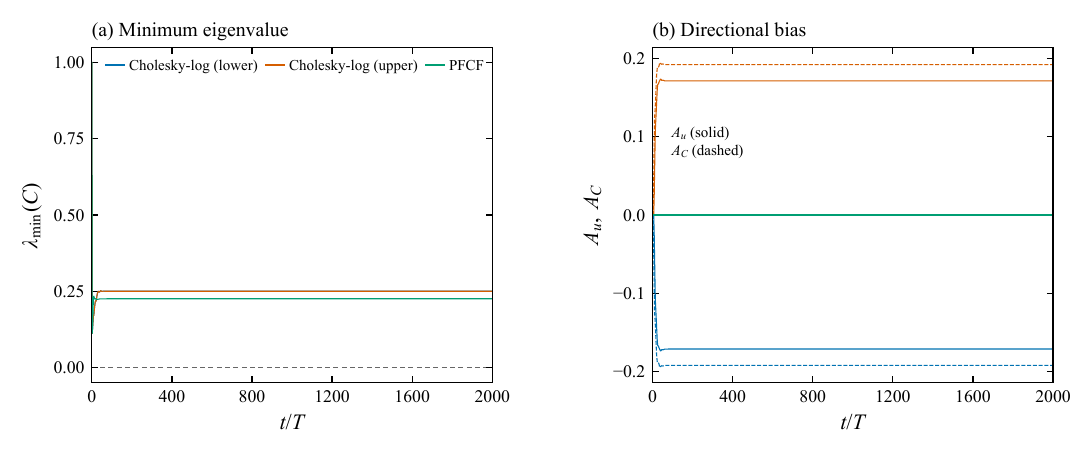}
\caption{Diagnostic time series at $\Wi=5$ over $0\le t/T\le 2000$ comparing lower-triangular Cholesky-log, upper-triangular Cholesky-log and PFCF: (a) global minimum conformation eigenvalue $\lambda_{\min}(\bC)$, with the dashed line marking zero; (b) normalised axial anisotropy measures $A_u$ (solid curves) and $A_C$ (dashed curves). Note that the lower- and upper-triangular $\lambda_{\min}(\bC)$ curves coincide in (a).}
\label{fig:12}
\end{figure}

After a brief start-up transient ($t/T\lesssim 50$), all three simulations settle onto steady plateaux (figure~\ref{fig:10}). Because $E_e$ and $E_k$ are invariant under $x\leftrightarrow y$ exchange, the lower- and upper-triangular Cholesky-log variants collapse onto identical energy levels ($E_e\approx 7.3\times 10^{-3}$ and $E_k\approx 1.0\times 10^{-3}$). By contrast, PFCF attains a noticeably higher elastic energy ($E_e\approx 8.2\times 10^{-3}$) and a lower kinetic energy ($E_k\approx 0.8\times 10^{-3}$), reflecting stronger polymer extension along the unskewed diagonal separatrices. The instantaneous fields at $t/T=2000$ (figure~\ref{fig:11}) reveal the exact spatial correspondence behind this energy split. The lower-triangular Cholesky-log solution forms wavy high-$R$ bands and skewed vortices aligned preferentially along the $y$-direction (panels~a,d), whereas the upper-triangular variant produces its exact $x\leftrightarrow y$ mirror image, with wavy bands and elongated vortices oriented along the $x$-direction (panels~b,e). Only PFCF preserves the fourfold symmetry of the forcing, maintaining straight diagonal polymer sheets and symmetric cellular vortices (panels~c,f).

Figure~\ref{fig:12} confirms that this mirrored symmetry breaking is unrelated to any loss of positive definiteness. Both Cholesky-log variants share an identical positive plateau at $\lambda_{\min}(\bC)\approx 0.25$, while PFCF remains strictly positive near $\lambda_{\min}(\bC)\approx 0.23$ (figure~\ref{fig:12}a; the slightly lower minimum in PFCF reflects the sharper peak stretching along its undeformed separatrices). Yet interchanging the lower- and upper-triangular factorisations cleanly reverses the sign of the axial anisotropy (figure~\ref{fig:12}b): the lower-triangular scheme locks onto $A_u\approx -0.17$ and $A_C\approx -0.19$, whereas the upper-triangular scheme settles onto $A_u\approx +0.17$ and $A_C\approx +0.19$, and PFCF maintains $A_u=A_C=0$ to machine precision. Because the physical forcing, initial condition, grid and WENO3/LLF operators are identical across all three runs, this exact sign reversal isolates the triangular factorisation ordering relative to the fixed Cartesian axes as the direct source of the bias.

The structural reason why the discrete Cholesky-log operator breaks $x\leftrightarrow y$ invariance is apparent from the parameterisation in \S\,2.2. For the lower-triangular representation $\bJ=\bL\bL^T$ with evolved variables $(q_1,q_2,q_3)=(\ln L_{11}, L_{21}, \ln L_{22})$ as in (\ref{eq:J-components})--(\ref{eq:cholesky-vars}), the scaled conformation components read
\begin{equation}
J_{xx}=\mathrm{e}^{2q_1},\qquad
J_{xy}=\mathrm{e}^{q_1}q_2,\qquad
J_{yy}=q_2^2+\mathrm{e}^{2q_3},
\label{eq:chol-lower-comp}
\end{equation}
whereas the upper-triangular representation $\bJ=\bU\bU^T$ with $(\tilde{q}_1,\tilde{q}_2,\tilde{q}_3)=(\ln U_{11}, U_{12}, \ln U_{22})$ in (\ref{eq:J-upper-components}) exchanges these roles:
\begin{equation}
J_{xx}=\mathrm{e}^{2\tilde{q}_1}+\tilde{q}_2^2,\qquad
J_{xy}=\tilde{q}_2\mathrm{e}^{\tilde{q}_3},\qquad
J_{yy}=\mathrm{e}^{2\tilde{q}_3}.
\label{eq:chol-upper-comp}
\end{equation}
Since $\bC=\bJ/f$ with the scalar invariant $f=(b-2+\tr\bJ)/b$ from (\ref{eq:recover-C}), any directional asymmetry between $J_{xx}$ and $J_{yy}$ transfers directly to $C_{xx}$ and $C_{yy}$. Mathematically, under the coordinate exchange $x\leftrightarrow y$ (represented by the permutation $\bJ\mapsto\mathbf{P}\bJ\mathbf{P}^T$), a lower-triangular factor $\bL$ transforms into an upper-triangular factor $\mathbf{P}\bL\mathbf{P}^T$. Consequently, although the continuous constitutive equations remain equivalent and the exact magnitude or onset threshold of bias can vary with the convective scheme and spatial resolution, applying component-wise nonlinear advection and interpolation to $(q_1,q_2,q_3)$ cannot commute with $x\leftrightarrow y$ exchange at the discrete level; instead, coordinate reflection maps the discrete lower-triangular scheme directly onto its upper-triangular counterpart, consistent with the exact mirror symmetry seen in figures~\ref{fig:11} and~\ref{fig:12}. While a formal modified-equation stability analysis of the coupled WENO3--Stokes system is beyond the present scope, equations~(\ref{eq:chol-lower-comp})--(\ref{eq:chol-upper-comp}) suggest a plausible physical pathway for how this broken discrete symmetry selects a preferred direction: because one normal component is purely exponential while the other mixes exponential and quadratic shear terms, grid-aligned discretisation errors near the steep separatrix stress layers may propagate unequally into $C_{xx}$ and $C_{yy}$. Any resulting imbalance in the polymer-stress residual $\delta\btau_p$ would enter the Stokes balance as an asymmetric numerical force perturbation $\nabla\cdot\delta\btau_p$ that, in the absence of fluid inertia ($\mathrm{Re}=0$) or chaotic mixing, could tilt the steady cellular vortices toward $y$ (lower-triangular) or $x$ (upper-triangular).

PFCF avoids this structural asymmetry by carrying out the reconstruction in the intrinsic local principal frame of $\bC$ rather than along a coordinate-ordered triangular hierarchy. Because the local eigenvectors rotate naturally with the polymer stretch field and the principal components carry no fixed Cartesian labels, the discrete operator does not treat $C_{xx}$ and $C_{yy}$ asymmetrically, consistent with its preservation of $A_u=A_C=0$ in the steady laminar regime. These controlled tests also clarify an important distinction in viscoelastic numerics: while \citet{hulsen2021} demonstrated that different SPD-preserving reformulations (such as LCR, Cholesky-log and square-root decompositions) can exhibit markedly different numerical stability, and \citet{zhang2023} focused on preserving eigenvalue bounds during tensor interpolation, the present mirrored bias shows that algebraic positivity alone does not guarantee directional or rotational symmetry of the discrete stress feedback. Achieving both requires geometric consistency in the reconstruction frame, which PFCF provides.

\subsection{High-\texorpdfstring{$\Wi$}{Wi} cellular-flow dynamics without artificial diffusion}

Most two-dimensional cellular-flow simulations of elastic turbulence focus on moderate Weissenberg numbers around $\Wi\approx 10$, whereas no-diffusion calculations at substantially higher $\Wi$ remain far less explored because steep stress gradients readily trigger numerical instability. To examine how stronger elasticity alters cellular-driven elastic turbulence in the absence of artificial conformation diffusion, we extend the $512^2$ PFCF calculations on $[0,4\pi]^2$ to $\Wi=50$ and $100$ over $0\le t/T\le 50\,000$, retaining a matched $\Wi=10$ run on the same domain as a baseline. Unlike studies in which added polymer diffusivity smooths stress layers and modifies linear stability or large-scale morphology \citep{gupta2019,dzanic2022periodicity,dzanic2022mad,beneitez2023}, the present runs include no explicit regularisation. At the same time, these single-resolution ($512^2$) simulations characterise the behaviour of the discrete FENE-P/PFCF system at $\Wi=50$ and $100$; whether quantitative burst statistics or transition thresholds shift under further mesh refinement remains an open question for future high-resolution studies.

\begin{figure}[t]
\centering
\includegraphics[width=\linewidth]{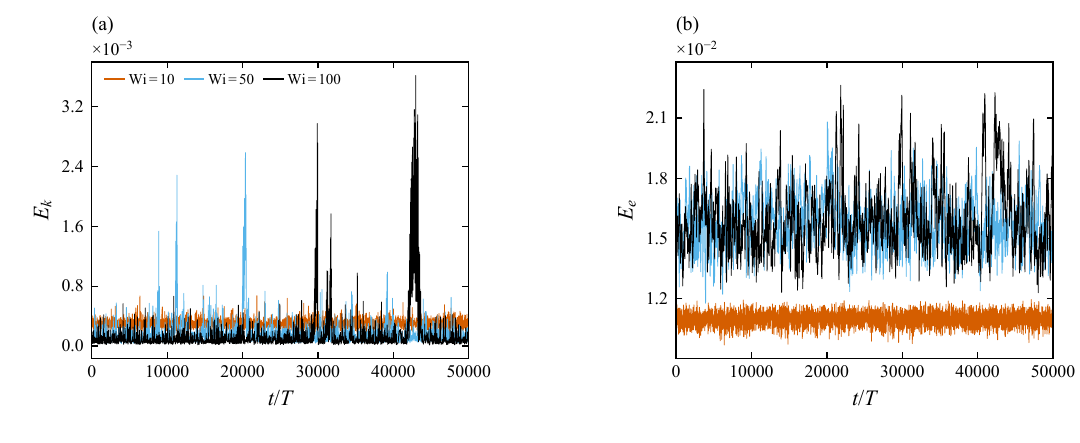}
\caption{Global energy histories for PFCF on the $512^2$ mesh at $\Wi=10$, $50$ and $100$ over $0\le t/T\le 50\,000$: (a) kinetic energy $E_k$; (b) elastic energy $E_e$.}
\label{fig:13}
\end{figure}

\begin{figure}[t]
\centering
\includegraphics[width=\linewidth]{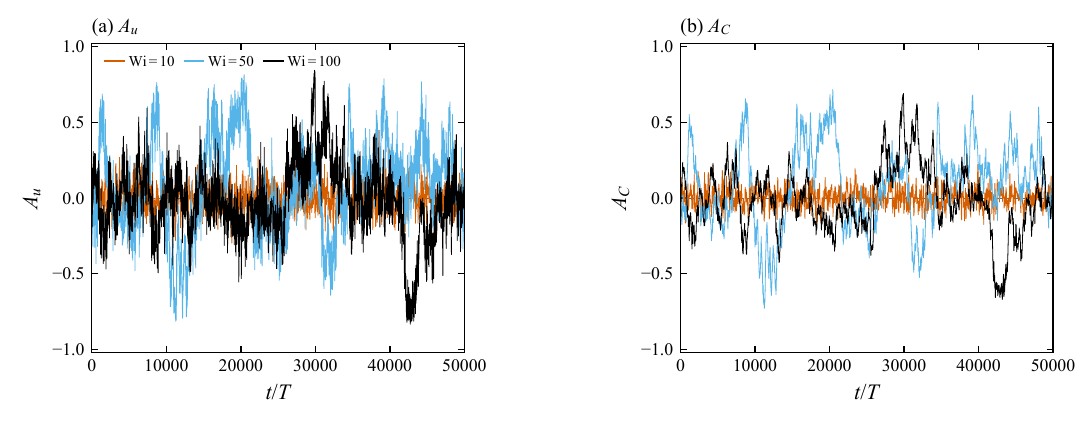}
\caption{Normalised axial anisotropy time series for PFCF on the $512^2$ mesh at $\Wi=10$, $50$ and $100$ over $0\le t/T\le 50\,000$: (a) velocity measure $A_u$; (b) conformation measure $A_C$.}
\label{fig:14}
\end{figure}

Increasing elasticity from $\Wi=10$ to $\Wi=50$ and $100$ produces a pronounced shift in both energy partition and temporal intermittency (figure~\ref{fig:13}). At $\Wi=10$, $E_k$ and $E_e$ remain relatively steady around $0.35\times 10^{-3}$ and $1.1\times 10^{-2}$, respectively. At $\Wi=50$ and $100$, the elastic energy rises substantially, fluctuating broadly around $E_e\approx 1.5\text{--}1.6\times 10^{-2}$ with excursions exceeding $2.2\times 10^{-2}$, whereas the baseline kinetic energy drops well below the $\Wi=10$ level (frequently below $0.15\times 10^{-3}$). This suppressed background state is not quiescent, however: it is punctuated by intermittent energetic bursts during which $E_k$ surges by roughly an order of magnitude—reaching peaks of approximately $2.6\times 10^{-3}$ at $\Wi=50$ (e.g., near $t/T\approx 11\,260$ and $20\,120$) and $3.5\times 10^{-3}$ at $\Wi=100$ (e.g., near $t/T\approx 29\,880$ and $42\,840$)—accompanied by transient drops in $E_e$ as stored elastic energy is released into fluid motion (figure~\ref{fig:13}a,b).

The axial anisotropy histories (figure~\ref{fig:14}) show that these kinetic-energy bursts coincide with transient large-scale directional reorganisations. At $\Wi=10$, $A_u$ and $A_C$ fluctuate modestly around zero (mostly within $\pm 0.25$ and $\pm 0.20$, respectively). By contrast, at $\Wi=50$ and $100$, both diagnostics execute large, multi-thousand-turnover swings between positive and negative values, reaching roughly $\pm 0.8$ in $A_u$ and $\pm 0.65\text{--}0.7$ in $A_C$. Crucially, neither high-$\Wi$ case locks permanently onto a single Cartesian axis; instead, over the $50\,000T$ integration, both flows alternate repeatedly between near-neutral intervals ($A_u, A_C\approx 0$), $x$-biased states ($A_u, A_C>0$) and $y$-biased states ($A_u, A_C<0$).

\begin{figure}[t]
\centering
\includegraphics[width=\linewidth]{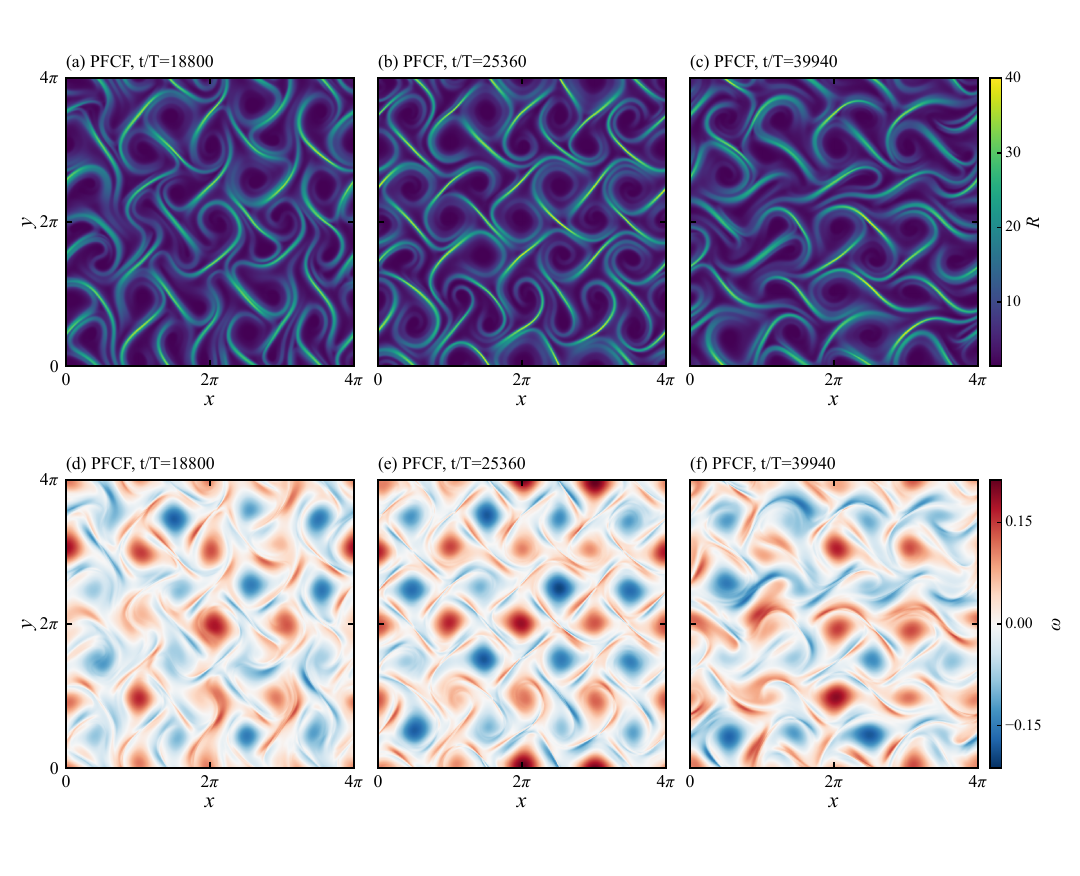}
\caption{Instantaneous fields for PFCF at $\Wi=10$ sampled across three directional states: (a,d) negatively biased ($t/T=18\,800$, $A_u,A_C<0$), (b,e) nearly neutral ($t/T=25\,360$, $A_u,A_C\approx 0$) and (c,f) positively biased ($t/T=39\,940$, $A_u,A_C>0$). Top row (a--c): polymer extension $R=(\tr\bC)^{1/2}$; bottom row (d--f): vorticity $\omega$.}
\label{fig:15}
\end{figure}

\begin{figure}[t]
\centering
\includegraphics[width=\linewidth]{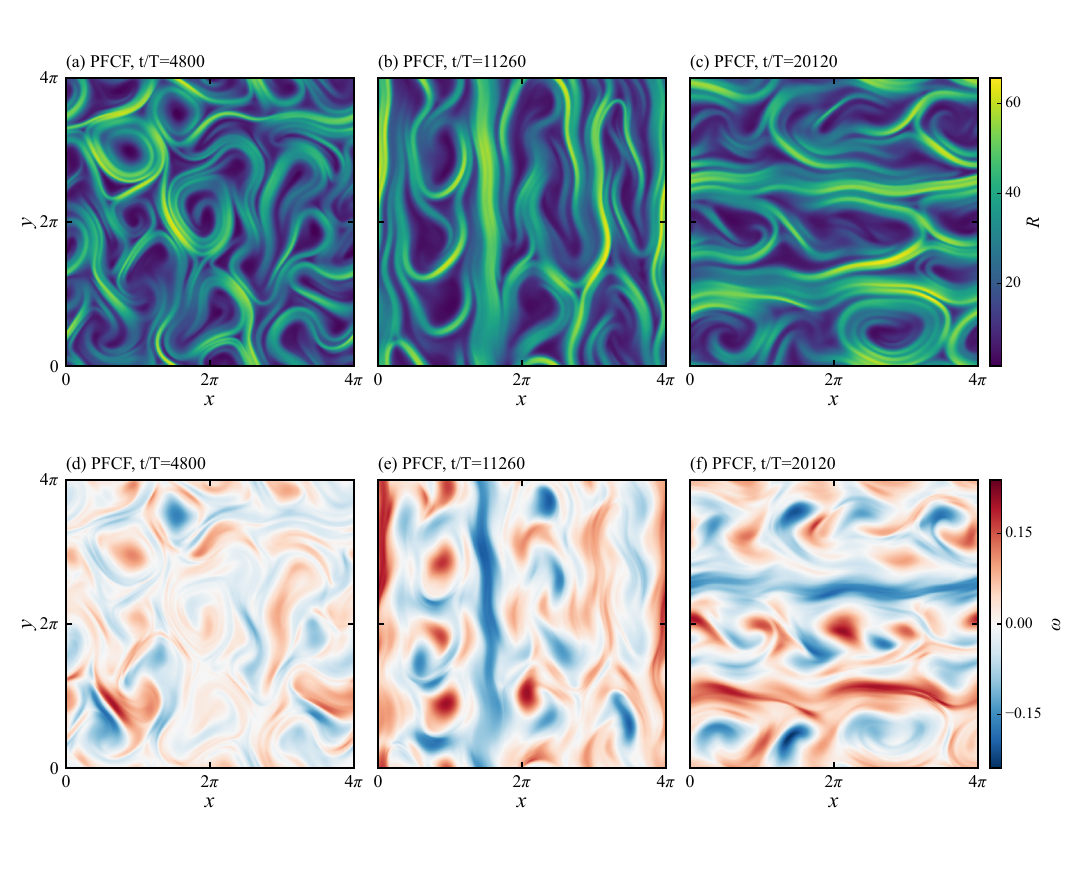}
\caption{Instantaneous fields for PFCF at $\Wi=50$ sampled across three directional states: (a,d) nearly neutral low-$E_k$ baseline ($t/T=4800$, $A_u,A_C\approx 0$), (b,e) negatively biased $y$-banded burst ($t/T=11\,260$, $A_u,A_C<0$) and (c,f) positively biased $x$-banded burst ($t/T=20\,120$, $A_u,A_C>0$). Top row (a--c): polymer extension $R$; bottom row (d--f): vorticity $\omega$.}
\label{fig:16}
\end{figure}

\begin{figure}[t]
\centering
\includegraphics[width=\linewidth]{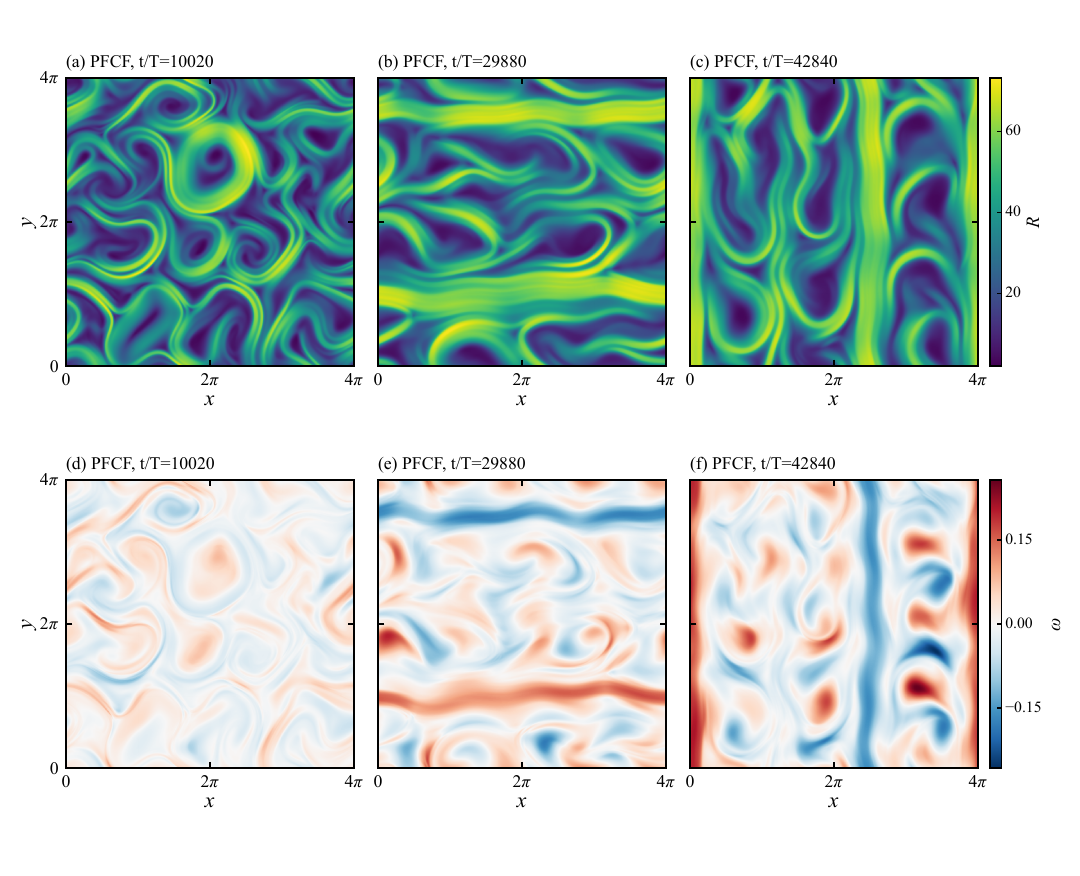}
\caption{Instantaneous fields for PFCF at $\Wi=100$ sampled across three directional states: (a,d) nearly neutral low-$E_k$ baseline ($t/T=10\,020$, $A_u,A_C\approx 0$), (b,e) positively biased $x$-banded burst ($t/T=29\,880$, $A_u,A_C>0$) and (c,f) negatively biased $y$-banded burst ($t/T=42\,840$, $A_u,A_C<0$). Top row (a--c): polymer extension $R$; bottom row (d--f): vorticity $\omega$.}
\label{fig:17}
\end{figure}

To link these directional diagnostics directly to physical flow structures, figures~\ref{fig:15}--\ref{fig:17} compare instantaneous snapshots deliberately sampled across the three representative bias regimes at each $\Wi$: a nearly neutral instant ($A_u, A_C\approx 0$), a negatively biased instant ($A_u, A_C<0$) and a positively biased instant ($A_u, A_C>0$). In the nearly neutral regime ($A_u, A_C\approx 0$), increasing elasticity markedly transforms the baseline cellular topology. At $\Wi=10$ ($t/T=25\,360$, figure~\ref{fig:15}b,e), the vorticity field retains a recognisable, albeit deformed, $4\times 4$ cellular lattice threaded by thin, folded polymer sheets. At $\Wi=50$ ($t/T=4800$, figure~\ref{fig:16}a,d) and $\Wi=100$ ($t/T=10\,020$, figure~\ref{fig:17}a,d), by contrast, the unbiased instants correspond to the suppressed low-$E_k$ baseline in figure~\ref{fig:13}(a): the cellular vorticity is substantially weakened and fragmented into irregular patches, while densely tangled elastic filaments permeate the domain without a coherent directional preference.

Comparing the negatively and positively biased snapshots highlights how directional anisotropy intensifies from gentle cellular modulation at $\Wi=10$ to domain-spanning shear banding at $\Wi=50$ and $100$. At $\Wi=10$, the moderate excursions in $A_u$ and $A_C$ reflect mild directional linkages across adjacent cells without destroying the underlying vortex array: when $A_u, A_C<0$ ($t/T=18\,800$, figure~\ref{fig:15}a,d), neighbouring vortices and stretched polymer strands show a slight vertical ($y$-directed) alignment, whereas when $A_u, A_C>0$ ($t/T=39\,940$, figure~\ref{fig:15}c,f), a comparable horizontal ($x$-directed) modulation emerges. At $\Wi=50$ and $100$, the biased instants coincide directly with the energetic $E_k$ bursts in figure~\ref{fig:13}(a) and exhibit dramatic large-scale reorganisation. During negatively biased episodes ($A_u, A_C<0$: $t/T=11\,260$ at $\Wi=50$, figure~\ref{fig:16}b,e; $t/T=42\,840$ at $\Wi=100$, figure~\ref{fig:17}c,f), the flow self-organises into coherent, domain-spanning vertical ($y$-aligned) bands of alternating vorticity, accompanied by bundled high-$R$ polymer sheets oriented along the $y$-direction. Conversely, during positively biased episodes ($A_u, A_C>0$: $t/T=20\,120$ at $\Wi=50$, figure~\ref{fig:16}c,f; $t/T=29\,880$ at $\Wi=100$, figure~\ref{fig:17}b,e), the flow adopts the orthogonal counterpart, forming horizontal ($x$-aligned) shear bands and $x$-oriented polymer sheets of comparable intensity and scale. Across all three $\Wi$, the $A>0$ and $A<0$ snapshots appear as statistically equivalent, nearly orthogonal images of one another, demonstrating that PFCF permits energetic bursts to nucleate symmetrically along either axis and subsequently relax back toward the disordered low-energy baseline.

\begin{figure}[t]
\centering
\includegraphics[width=\linewidth]{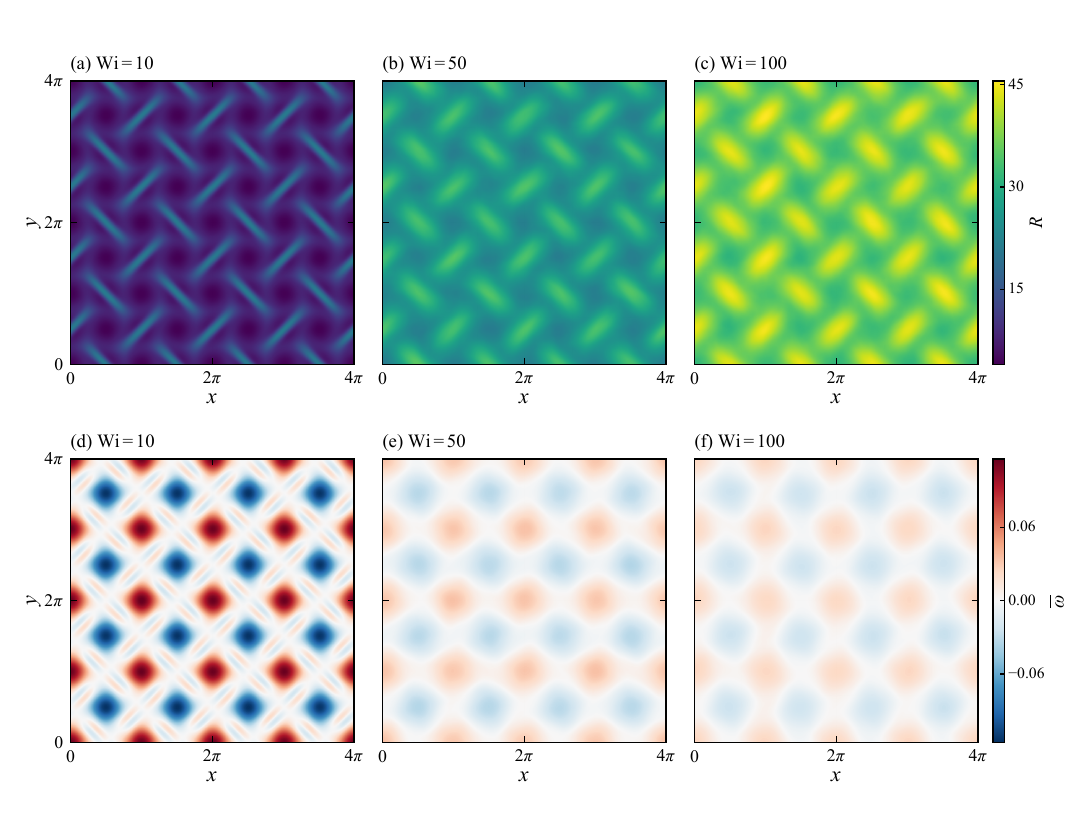}
\caption{Time-averaged fields for PFCF over $0\le t/T\le 50\,000$ at $\Wi=10$ (a,d), $\Wi=50$ (b,e) and $\Wi=100$ (c,f): (a--c) mean polymer extension $R$; (d--f) mean vorticity $\overline{\omega}$.}
\label{fig:18}
\end{figure}

\begin{figure}[t]
\centering
\includegraphics[width=0.5\linewidth]{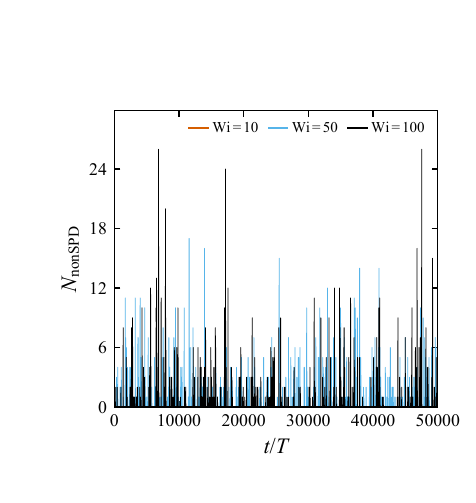}
\caption{Time histories of the number of grid nodes with non-positive-definite conformation tensors, $N_{\mathrm{nonSPD}}$, for PFCF on the $512^2$ mesh at $\Wi=10$, $50$ and $100$ over $0\le t/T\le 50\,000$.}
\label{fig:19}
\end{figure}

Despite these vigorous transient rearrangements, the long-time averages retain the $4\times 4$ cellular imprint of the periodic forcing across all three Weissenberg numbers (figure~\ref{fig:18}). As $\Wi$ increases from $10$ to $100$, the time-averaged polymer extension grows markedly across the cells (figure~\ref{fig:18}a--c), whereas the mean vorticity amplitude $|\overline{\omega}|$ weakens progressively (figure~\ref{fig:18}d--f). Thus, stronger polymer feedback damps the mean cellular circulation while preserving the forcing-imposed lattice topology on average. Retaining large-scale forcing features in the mean field aligns with the objective of earlier no-diffusion cellular-flow studies at $\Wi=10$ \citep{gupta2019,yerasi2024}; however, whereas Cholesky-log mean fields at $\Wi=10$ exhibited directional bias or lattice distortion, PFCF preserves strict $x\leftrightarrow y$ exchange symmetry in the mean field all the way up to $\Wi=100$, where the cellular imprint coexists with intermittent, bidirectional banded bursts. Whether these transient banded episodes bear any mechanistic relation to coherent structures or centre-mode instabilities in other viscoelastic shear flows \citep[e.g.][]{lewy2025} lies beyond the scope of the present cellular-forcing study.

Finally, figure~\ref{fig:19} documents the numerical positivity diagnostics over the $50\,000T$ integrations. At $\Wi=10$, $N_{\mathrm{nonSPD}}$ remains negligible on the plotted scale; at $\Wi=50$ and $100$, occasional spikes appear, reaching maxima of $17$ and $26$ nodes, respectively—less than $0.01\%$ of the $512^2$ ($262\,144$-node) grid—without triggering blow-up. As noted in \S\,2.3, the two-dimensional symmetric eigendecomposition remains real even if one eigenvalue transiently crosses zero, and no eigenvalue clipping or SPD flooring is applied in these runs. These isolated non-SPD counts therefore reflect occasional local loss of the physical SPD constraint in steep high-$\Wi$ filaments rather than an SPD guarantee, demonstrating instead that PFCF remains numerically robust without artificial conformation diffusion up to $\Wi=100$.

\section{Conclusions}

We have introduced a local principal-frame conformation formulation (PFCF) for simulating viscoelastic flows at high Weissenberg numbers without artificial conformation diffusion, and examined how discrete tensor representations govern spatial symmetry and large-scale organisation in two-dimensional periodically forced Stokes cellular flows. Rather than evolving nonlinear logarithmic or Cholesky variables tied to fixed Cartesian axes, PFCF retains the physical conformation tensor $\bC$ as the state variable, projects stencil states onto a shared upwind frame aligned with the local principal stretching directions for bounded flux reconstruction, and rotates the resulting interface flux back to the global basis for conservative assembly. This design unifies interpolated and evolved tensor variables within a consistent local eigenframe while treating the $x$ and $y$ directions symmetrically at the formulation level.

Controlled paired comparisons against the Cholesky-log formulation under identical Stokes and WENO3/LLF discretisations across $\Wi=1$--$10$ reveal a fundamental distinction between algebraic positivity and discrete spatial symmetry. Although Cholesky-log strictly maintains positive definiteness ($\lambda_{\min}(\bC)>0$) in every test, it breaks the $x$--$y$ exchange symmetry of the cellular forcing already in the steady laminar regime ($\Wi=3$ and $5$), developing a persistent $y$-aligned bias that deepens at $\Wi=6$ and locks the flow onto a deformed, weakly fluctuating wavy lattice at $\Wi=10$. Swapping from the lower-triangular ($\bJ=\bL\bL^T$) to the upper-triangular ($\bJ=\bU\bU^T$) Cholesky-log representation at $\Wi=5$ cleanly inverts the sign of the axial anisotropy ($A_u\approx \mp 0.17$, $A_C\approx \mp 0.19$) and produces the exact $x\leftrightarrow y$ mirror-image flow field. This mirrored reversal isolates the fixed Cartesian triangular factor hierarchy—which assigns unequal single-factor and mixed-sum roles to $J_{xx}$ and $J_{yy}$—as the origin of the coordinate locking. By contrast, PFCF eliminates this directional bias, preserving fourfold laminar symmetry ($A_u=A_C=0$ within round-off) for $\Wi\le 5$, capturing an unbiased transition to unsteady motion at $\Wi=6$, and sustaining statistically symmetric, cell-deforming elastic turbulence at $\Wi=10$.

Extending the diffusion-free PFCF simulations on $[0,4\pi]^2$ ($512^2$ mesh) up to $\Wi=100$ demonstrates that the formulation remains numerically stable over long integration windows ($50\,000T$) without explicit stress diffusion or eigenvalue clipping, with isolated non-SPD nodes remaining below $0.01\%$ of the grid. As $\Wi$ increases from $10$ to $50$ and $100$, the flow enters an intermittent regime characterised by elevated elastic energy and a suppressed kinetic-energy baseline interrupted by large-amplitude $E_k$ bursts. Instantaneous snapshots sampled across near-neutral ($A_u,A_C\approx 0$), negatively biased ($A_u,A_C<0$) and positively biased ($A_u,A_C>0$) intervals show that these bursts correspond to domain-spanning $y$- or $x$-aligned shear bands that emerge symmetrically along both axes and subsequently relax back to a disordered low-energy state, while the long-time mean fields retain the $4\times 4$ cellular imprint of the forcing.

Taken together, these findings establish that algebraic preservation of symmetric positive definiteness is not sufficient, on its own, to guarantee physical fidelity in viscoelastic simulations: geometric consistency of the discrete reconstruction frame is equally critical in preventing spurious directional locking of polymer-stress feedback. Natural directions for future work include systematic mesh-refinement and runtime assessments at high $\Wi$, as well as extending the local principal-frame strategy to three-dimensional and wall-bounded viscoelastic flows.

\bibliographystyle{jfm}
\bibliography{pfcf-jfm-references}

\end{document}